%% file: 00_Main.tex
\documentclass[a4paper,fleqn]{cas-dc}

\usepackage[numbers]{natbib}
\usepackage{float}
\usepackage{wasysym}
\usepackage{comment}
\usepackage{soul}
\usepackage{hyperref}
\usepackage{multicol}
\usepackage{lineno}
\usepackage{comment}
\usepackage{ltablex}
\keepXColumns
\usepackage{makecell} 
\usepackage{fontspec}
\usepackage{varwidth} 
\usepackage{lipsum}
\usepackage{multicol}
\usepackage{multirow}
\usepackage{booktabs}
\usepackage{mwe}
\usepackage{enumerate}
\usepackage{verbatim}
\usepackage{overpic}
\usepackage{indentfirst}
\usepackage[dvipsnames,HTML]{xcolor}
\usepackage{adjustbox}
\usepackage{color, colortbl}
\usepackage{hyperref}
\usepackage{caption}
\usepackage{subcaption}
\usepackage{booktabs}
\usepackage{tabularx}                   
\usepackage{threeparttable}
\usepackage{float}
\usepackage{soul}
\usepackage{comment}
\usepackage{threeparttable}
\usepackage{graphicx}
\usepackage{url}
\usepackage{amsmath,amssymb,amsfonts}
\usepackage{graphicx}
\usepackage{textcomp}
\usepackage{multirow}
\usepackage{bm}
\usepackage{placeins}
\usepackage{flafter}

\makeatletter
\AtBeginDocument{%
  \def\ps@first{%
    \let\@oddhead\@empty
    \let\@evenhead\@empty
    \def\@oddfoot{\hfill\thepage\hfill}%
    \let\@evenfoot\@oddfoot}%
}
\makeatother
\def\tsc#1{\csdef{#1}{\textsc{\lowercase{#1}}\xspace}}
\tsc{WGM}
\tsc{QE}

\makeatletter
\gdef\@fpsadddefault{\def\fps@table{htbp}\def\fps@figure{htbp}}
\makeatother

\begin{document}
\let\WriteBookmarks\relax
\def\floatpagepagefraction{1}
\def\textpagefraction{.001}

\shorttitle{Leg up, tablet down}    

\shortauthors{Messiou et al.}  


\title [mode = title]{Leg up, tablet down: How excitation spectrum and sitting posture affect whole-body vibration transmission}  

\tnotemark[1] 

\tnotetext[1]{} 

%

\author[1]{Chrysovalanto Messiou}
\cormark[1]
\ead{c.messiou@tudelft.nl}
\fnmark[1]

\credit{Conceptualization, Software, Methodology, Validation, Formal analysis, Data Curation, Writing – review \& editing, Writing – original draft; Visualization}

\affiliation[1]{organization={Cognitive Robotics, TU Delft},
                addressline={Mekelweg 2}, 
                city={Delft},
                postcode={2628CD}, 
                state={Delft},
                country={the Netherlands}}

\author[1]{Georgios Papaioannou}
\ead{g.papaioannou@tudelft.nl}

\credit{Conceptualization, Methodology, Data Curation, Writing – Review \& Editing, Project Administration, Supervision, Funding Acquisition}

\cortext[1]{Corresponding author}


\begin{abstract}
Whole-body vibration transmission from the seat to the occupant is known to depend on sitting posture, but the role of the input excitation signal itself, and the comparability of results across studies with differing excitation spectra, remains poorly understood. 
This paper presents a new within-subject experiment recording seat-to-head, seat-to-trunk, and seat-to-pelvis frequency response functions across four seated postures, and uses these data to address two research questions: (RQ1) the effect of the excitation signal on the estimated frequency response function, and (RQ2) the effect of posture on the frequency response functions. 
RQ1 compared the present experiment (near-constant power spectral density up to 12~Hz) to a previously collected dataset (declining-ramp excitation), under matched posture and equal, non-overlapping participant cohorts ($N=16$ per experiment). 
RQ2 compared four postures (erect normal, erect with leg up, erect with tablet, and forward lean with tablet) within the present experiment ($N=28$). 
Linear mixed-effects models were used, with magnitude-squared coherence incorporated as an observation weight to account for differences in estimate reliability across conditions. 
The excitation signal had a significant, frequency-dependent effect on frequency response function magnitude, concentrated in trunk responses with differences growing toward the upper end of the measured frequency range.
Sitting posture changed the pattern of vibration transmission rather than simply scaling it: crossing one leg over the other reduced transmission across most body directions; leaning forward reduced transmission at frequencies above 2.4~Hz; and holding a tablet upright increased head nodding and vertical head motion while reducing trunk rotation.
These findings indicate that transmissibility results from studies using different excitation signals should not be compared directly without accounting for coherence, and that vibration assessments should explicitly account for posture rather than assume a single reference posture is representative.
\end{abstract}


\begin{highlights}
\item A new whole-body vibration experiment across four seated postures is presented.
\item Excitation signal shape affects vibration transmission estimates, particularly at higher frequencies.
\item Crossing one leg over the other reduced vibration transmission across most body segments and directions.
\item Leaning forward reduced vibration transmission to the body at frequencies above 2.4~Hz.
\item Holding a tablet upright increased head nodding and vertical motion while reducing trunk rotation.
\end{highlights}



\maketitle
\pagestyle{plain} 
\input{01_Introduction}

\input{02_Methods}

\input{03_Results}

\input{04_Discussion}

\input{05_Conclusion}

\printcredits

\section*{Acknowledgments}
The authors would like to acknowledge Floor Nützel, Tim Wassenaar, Mees Jagerman, and Jelmar de Koning for conducting the experiments as part of their Bachelor End Project. 
The authors would also like to thank Riender Happee for sharing the Experiment 1 dataset.

\appendix
\input{06_Appendix}


\bibliographystyle{cas-model2-names}
\bibliography{00_Main}



\end{document}

%% file: 01_Introduction.tex
\section{Introduction} \label{sec:Introduction}

Human exposure to whole-body vibration (WBV) in seated occupants remains a central challenge in vehicle design, provoking discomfort, postural instability, and musculoskeletal loading \citep{griffin1991handbook,Paddan2002, nawayseh2015seating}.
All of these will be further challenges by the introduction of AVs further exacerbates these due to reduced anticipation of expected motion and unconventional seating postures \citep{papaioannou2025occupants, yunus2025review}.
Other transport modes, like rail vehicle and two-wheelers \citep{papaioannou2025occupants}, experience similar challenges with regards to seated human response to vibrations induced by the road. 
Seated human responses have traditionally been characterized using frequency-response functions (FRFs), such as seat-to-head (STHT) or seat-to-torso transmissibility, derived from population-based experiments. 
This work will explore methodological aspects of assessing STHT and the effect of posture, direction and body segment on the response.

The transmission and perception of whole-body vibrations from the seat to the occupants' body and head are significantly affected by sitting posture and support conditions \cite{papaioannou2023impact}.
With the ``back-on" posture, vertical head motion shows a distinct peak around 5 Hz and less variation between subjects than with a ``back-off" posture, which provokes additional peaks around 8 Hz and second peaks around 10–15 Hz \cite{paddan1988transmission}. 
These results were later validated by other works \cite{Matsumoto1998movement,zimmermann1997effects,matsumoto2002n,m2010influence,mandapuram2011analyses}
For horizontal perturbations without a backrest, transmissibilities for the longitudinal, vertical, and pitch axes of the head are greatest at about 2 Hz, whereas contact with the backrest greatly increases head vibration above 4 Hz, causing a second peak at about 6 to 8 Hz \cite{paddan1988transmissionII}. 
Changing pelvic orientations impacts the transmissibility magnitude, which increases or decreases compared to a neutral pelvic position when an anterior or posterior orientation is adopted \cite{zimmermann1997effects}. 
Sitting posture also affects trunk and head postural stabilization; head motion increases significantly in fore-aft and pitch responses when a head-down posture is adopted, whereas low back support allows for more efficient head stabilization \cite{mirakhorlo2022effects}.
Despite significant work in the literature, most of these studies are using motion platforms without the vehicle environment and with rigid seats, while focusing on conventional postures (e.g., erect and slouched) and neglecting the effect of upper or lower limbs. 

Upper limb engagement and localized body segment configurations introduce further variation in the dynamic response, while lower limb play a significant role on postural stabilization\cite{osth2014method} . 
The back support shifts the maximum fore-aft and lateral transmissibility from around 2–3 Hz to 1–2 Hz, while the placement of the hands on a steering wheel increases the magnitude of single-axis fore-aft and lateral transmissibilities in the 2–6 Hz and 2–4 Hz ranges \cite{mandapuram2011analyses}. 
This position of the arms affects biomechanics by providing an additional vibration input or acting as a vibration absorber \cite{mansfield2005effect}. 
When exploring a forward lean posture with hands on a table, the seat-to-head transmissibility (STHT) illustrates a maximum amplitude at 2 Hz but displays an additional peak around 6 Hz that is absent in standard postures, which is related to hand activities and the motion of other body parts \cite{bhiwapurkar2016effects, griffin1991handbook}.
However, limited literature has considered postures with varying upper and lower limbs positions, which could be adopted in a more living-room-oriented vehicle interior. 
Such postures will be explored in this work. 

Beyond postural changes, the accuracy and comparability of these measured dynamic responses are highly sensitive to sensor placement and excitation characteristics (amplitude and frequency). 
Because head pitch motion mostly affects head translational motion, variations occur in fore-aft motion with different measurement positions along the vertical axis of the head, and in vertical motion with different measurement positions along the fore-aft axis \cite{paddan1992transmission}. 
Minor differences in peak amplitudes can occur due to precise measurement locations at the head, pointing out the need for standardizing the process and equipment to achieve comparable outcomes \cite{hinz2010seat}.
Furthermore, the choice of perturbation axis alters the captured transmissibility; triaxial perturbations, including simultaneous components on the x-, y-, and z-axes, slightly affect the resonance frequency and decrease the transmission amplitude compared to single-axis transmissibilities, highlighting the distinct effect of multi-axial excitations \cite{hinz2010seat}.
The amplitude has also been proven to affect the response of transmissibilities. \cite{bhiwapurkar2016effects}.
However, there are limited works comparing across studies the effect of excitation and frequency on the response across three dimension.
Meanwhile, limited to no studies consider the coherence (i.e., a reliability metric for the quality of transmissibilities) in their comparisons between- and/or within-experiments despite most of the works assuming the human body as a linear system to extract these transmissibilities. 
Therefore, unreliable data with low-coherence are potentially considered to extract conclusions around the effect of various factor on transmissibilities.

In this study, we conduct a human participant experiment to address these gaps and experimentally assess seat-to-body frequency response functions across four sitting postures and three body segments (pelvis, head and trunk). 
We also compare our experimental results to a previously collected dataset (between experiments comparison) that used a different excitation spectrum under a matched posture. 
This study aims to answer the following two research questions:

\begin{itemize}
    \item[RQ1.] What is the effect of the excitation signal on the estimated seat-to-head/torso/pelvis frequency response function?
    \item[RQ1.] What is the effect of the posture on the estimated seat-to-head/torso/pelvis frequency response function? 
\end{itemize}

%% file: 02_Methods.tex
\section{Methods} \label{sec:Methods}


This work utilizes two datasets. 
The first, \textbf{Experiment 1}, is extracted from \cite{mirakhorlo2022effects} and is used for comparison purposes; specifically, the erect posture with high back support was selected as it most closely matches the neutral erect posture used in the present experiment. 
The second dataset, \textbf{Experiment 2}, is a contribution of this work and is presented here for the first time.
This experiment employs a within-subject design, with posture serving as the independent variable.


\subsection{Ethics}

The experiment of this work (Experiment 2) was approved by the Human Research Ethics Committee of the Delft University of Technology (HREC), under application number 962. 
All participants gave their written informed consent before participation in the study, and were compensated for their participation with a \texteuro10 gift card.

\subsection{Participants}

The experiment was conducted with 39 healthy participants (11 females and 28 males).
The participants had an average body mass of $76.6 \pm 9.5$~kg, an average height of $184.8 \pm 8.2$~cm, an average age of $21.8 \pm 2.0$~years, and an average body mass index (BMI) of $22.4 \pm 2.1$. 
From the initial sample, five participants were excluded because of failed trials. 
Two participants were excluded because of calibration-related issues, and one participant aborted the experiment due to severe motion sickness symptoms. 
Additionally, one participant was excluded because of low coherence across responses, and two were excluded because their responses were not well synchronized with the excitation signal.
This resulted in a final sample size of $N=28$ (8 females and 20 males). 

\subsection{Apparatus}

\begin{figure}
    \centering
    \includegraphics[width=0.8\linewidth]{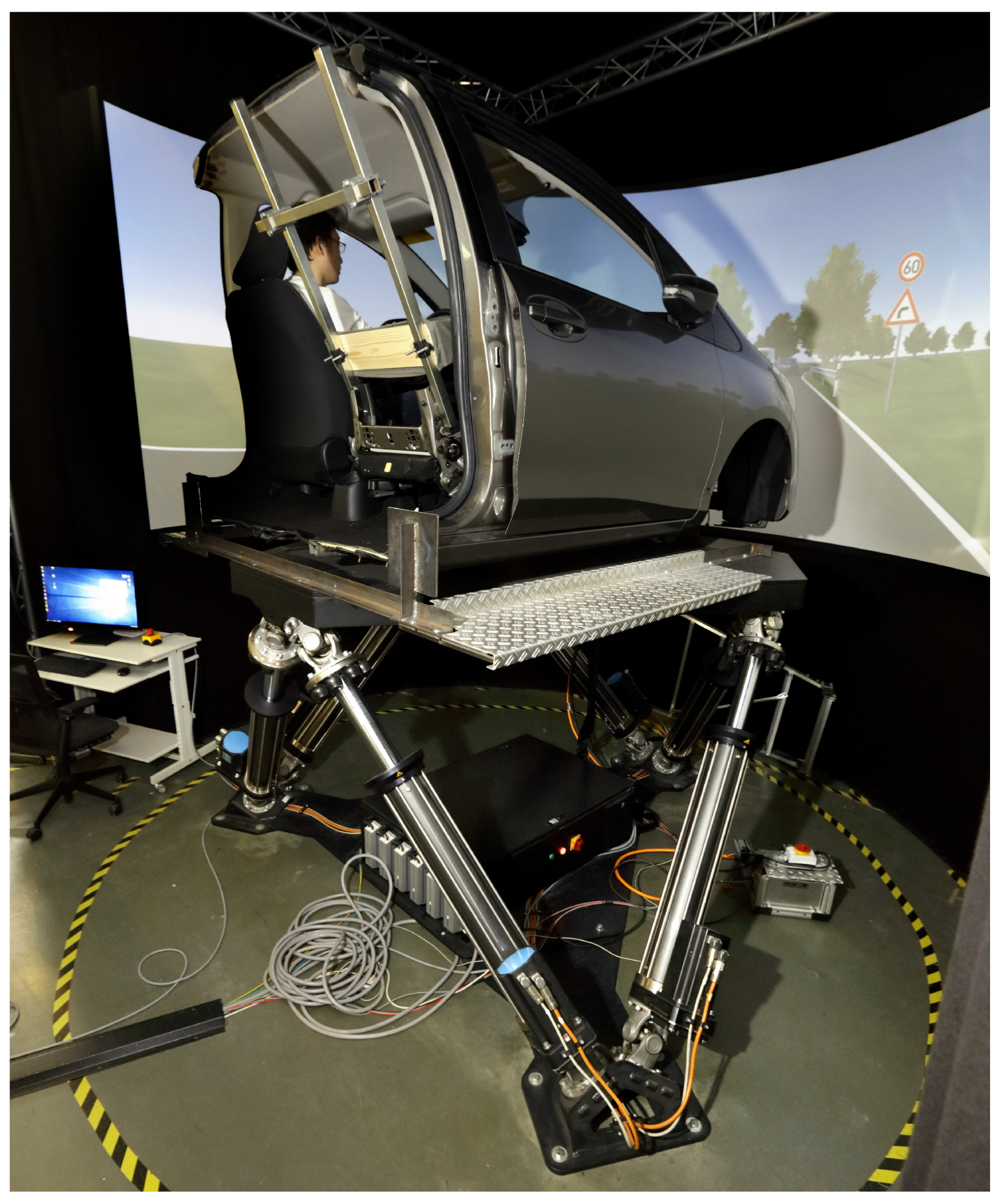}
    \caption{The Delft University of Technology Advanced Vehicle Simulator (DAVSi).}
    \label{fig:DAVSI}
\end{figure}

Whole-body vibration was delivered using the DAVSi (Delft University of Technology Advanced Vehicle Simulator, Figure~\ref{fig:DAVSI}), a six-degree-of-freedom hexapod motion platform with a Toyota Yaris mock-up attached \cite{Khusro_Zheng_Grottoli_Shyrokau_2020}. 
The seat consisted of the bottom part of a Toyota Yaris passenger seat, with the original back support replaced by an adjustable steel frame equipped with cushion pads; the high back support configuration was used in both Experiment 1 \citep{mirakhorlo2022effects} and Experiment 2 (current experiment). 
Hexapod platform motion was recorded at a sampling frequency of 100~Hz.
Body kinematics were recorded using the Xsens motion capture suit \cite{xsens_movella2025}. 
Due to suit availability, two versions were used across participants: the Xsens Link suit (240~Hz) for participants 1--8 and 23--39, and the Xsens Awinda suit (60~Hz) for participants 9--22. 
Both sampling rates substantially exceed the frequency range of interest for whole-body vibration (0--12~Hz), and the difference in sampling rate between the two suit versions is not expected to affect the results.
Anthropometric measurements (height, body mass,	arm span, shoulder height, shoulder width, foot length, ankle height, knee height, hip width, hip height, trunk height and shoe thickness) were taken using a measuring tape and a calibrated scale prior to the experiment, and used for Xsens suit calibration.

\subsection{Excitation signal}

\begin{figure}
\begin{subfigure}{\linewidth}
    \centering
    \includegraphics[width=1\linewidth]{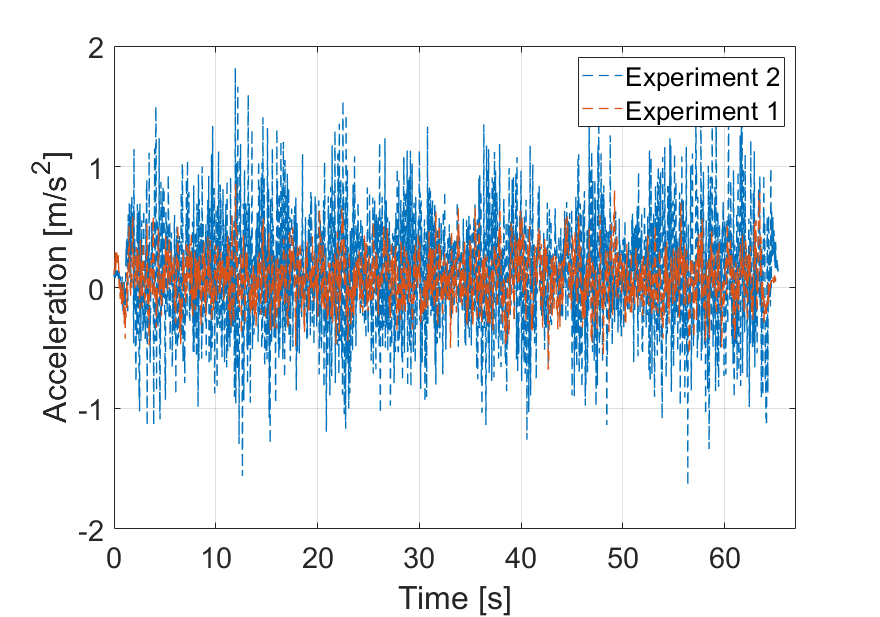}
    \caption{ }
    \label{fig:stimulusTime}
\end{subfigure}
\begin{subfigure}{\linewidth}
    \centering
    \includegraphics[width=1\linewidth]{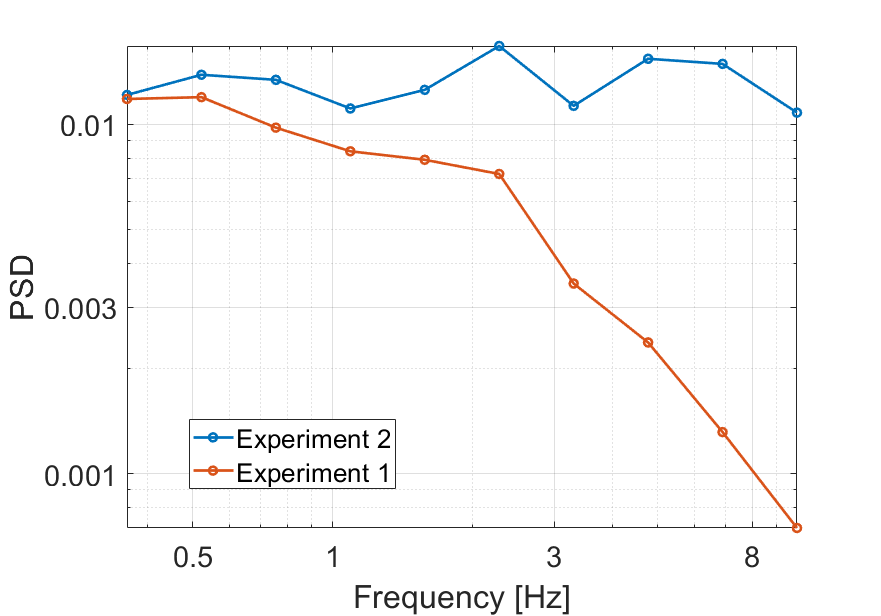}
    \caption{ }
    \label{fig:stimulusFreq}
\end{subfigure}
\caption{Comparison of the excitation signal in (A) time domain, and (B) frequency domain}
\label{fig:stimulus}
\end{figure}

The excitation stimulus consisted of a random noise signal with a frequency bandwidth of 0.1--12~Hz and an RMS acceleration of $0.3\,\mathrm{m/s^2}$ (Figure~\ref{fig:stimulusTime}), delivered separately along the $X$, $Y$, and $Z$ axes. 
Each trial lasted approximately 60~seconds per direction, with 3-second fade-in and fade-out ramps applied to avoid abrupt onset and offset. 
The hexapod platform acceleration served as the excitation signal for FRF estimation in both experiments, with the same excitation signal used across all three directions.

To compare the excitation characteristics of Experiment 1 \cite{mirakhorlo2022effects} with those of Experiment 2 (current experiment), the input acceleration signals were analyzed in the frequency domain. 
Since the two datasets were acquired at different sampling frequencies (100~Hz for Experiment 2 and 240~Hz for Experiment 1), direct comparison of the raw spectra was not appropriate due to differences in spectral resolution and frequency discretization; details of the comparison method are given in Section~\ref{sec:Statistical analysis}. 
Figure~\ref{fig:stimulusFreq} shows the resulting logarithmically binned input power spectral density distributions for both experiments between 0.3 and 11~Hz.

In both experiments, the measured hexapod platform acceleration was used as the excitation signal for FRF estimation (i.e., seat acceleration). 
We assume that seat motion closely follows hexapod platform motion due to rigid seat connection. 
Hence, platform acceleration provides a valid approximation for the seat acceleration.



\subsection{Experimental procedure}

Prior to the start of the experiment, participants were instructed to read the information letter about experimental procedure and potential risks, and to sign the informed consent form. 
Then, participants wore the motion capture suit to record body movement. 
Anthropometric measurements were then taken, and the experimenters calibrated the Xsens suits following the standardized calibration procedure.

Participants were exposed to the vibration stimulus in four seated postures (Figure~\ref{fig:Postures}), presented in randomised order to counteract order effects. 
The postures were selected as realistic postures for seated occupants in future vehicles with a more living-room-oriented interior, and to vary the upper and lower limb positions:

\begin{figure}
    \centering
    \includegraphics[width=0.9\linewidth]{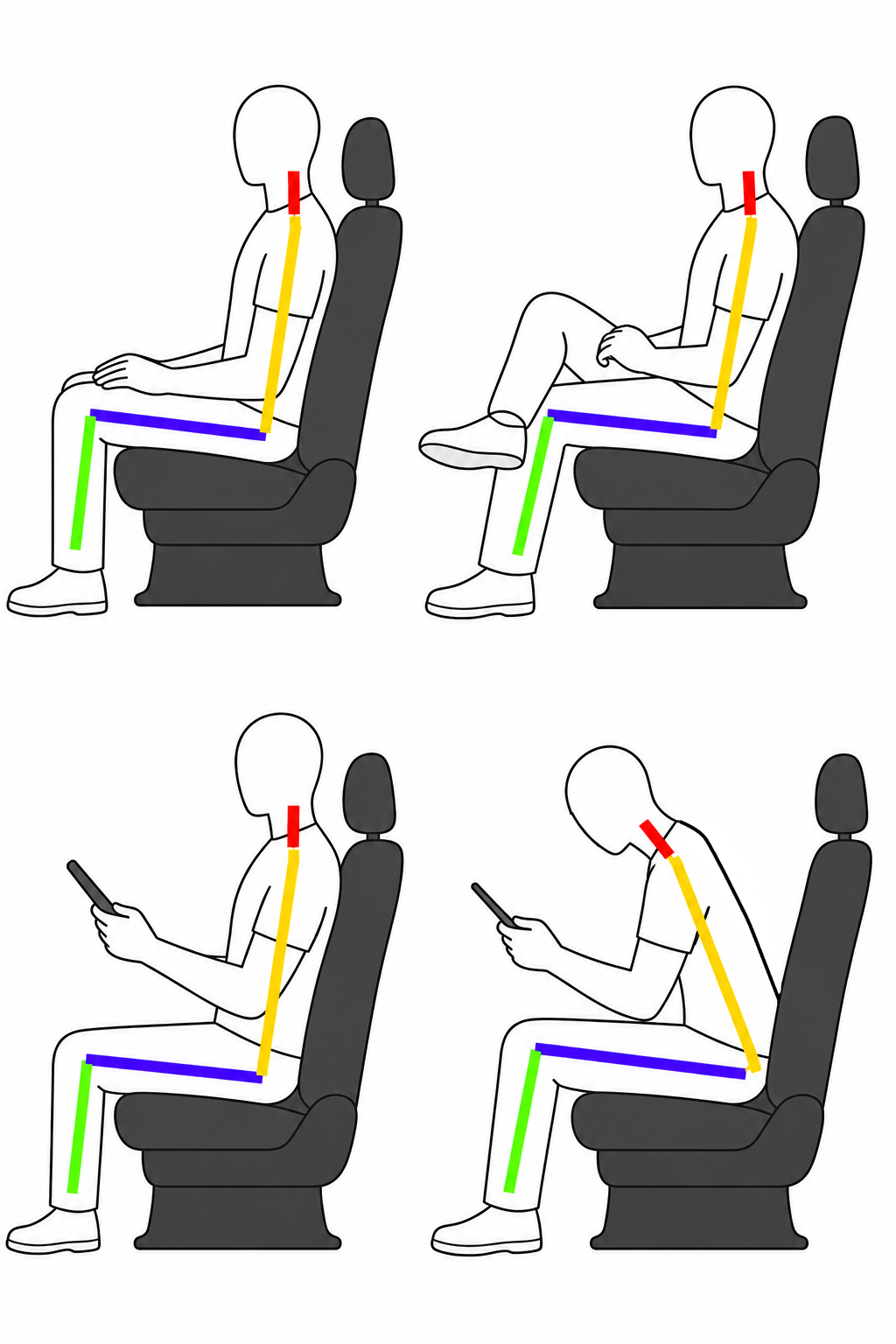}
    \caption{The four seated postures used in Experiment 2. Top left: erect normal. Top right: erect with leg up. Bottom left: erect normal w/tablet. Bottom right: erect forward lean w/tablet.}
    \label{fig:Postures}
\end{figure}

\begin{itemize}
    
    \item \textbf{Erect Normal (NO)} is a standard seating position with the back straight against the seat and their legs in around $90^\circ$ with their knees. 
    Erect Normal was replicated from Mirakhorlo et al. \cite{mirakhorlo2022effects} (Experiment 1). 
    This was used as a benchmark and was modified by a single factor (leg position, tablet task, or forward lean with tablet) for the other three postures.
    \item \textbf{Erect Leg Up (LU)} is similar to NO but also crosses one leg over the other at the ankle point.
    \item \textbf{Erect Normal w/Tablet (NT)} is similar to NO but also with the arms holding a tablet and their elbows in a $90^\circ$ angle. 
    \item \textbf{Erect Forward Lean w/Tablet (FL)} is the same as NT, however, the participant leans forward so that their back does not stay in contact with the backrest. 

\end{itemize}

A separate recording was made for each posture and each excitation direction ($X$, $Y$, $Z$). 
Participants watched a sports video on the tablet during NT and FL postures as in \citet{xuantest} and \citet{papaioannou2026does}; the video served as a non-driving activity to maintain a naturalistic tablet-use posture. It was neither treated as an independent variable nor considered in the analysis of this work.
Participants' motion sickness was monitored throughout the experiment recording the Misery Scale (MISC) \cite{MISCscore} every minute. 
The experiment was aborted if MISC $>$ 6, and the experiment was paused for an extended break if MISC $>$ 4. 
Participants could withdraw at any time.
MISC was recorded only for monitoring, and is not used in the analysis.

\subsection{Data Processing}

Prior to FRF estimation, all motion signals were resampled to a common sampling frequency of $f_s = 200\,\text{Hz}$: Xsens data were downsampled from 240~Hz (XSens Link) or upsampled from 60~Hz (Awinda) as appropriate depending on the suit, and hexapod data were upsampled from 100~Hz. 
Temporal alignment between the Xsens and hexapod signals was achieved via cross-correlation, which identifies and corrects for any fixed time delay between the two recording systems.

FRFs are estimated using Welch's method, implemented via \texttt{tfestimate} (MATLAB 2022b) with a Hann window spanning the full analysis segment (\texttt{nfft} samples), no overlap, and a frequency resolution determined by \texttt{nfft} and the sampling frequency. 
For each input-output channel pair, this yields a complex-valued transfer function estimate $\hat{H}(f)$, from which gain (magnitude, $|\hat{H}(f)|$) and phase ($\angle\hat{H}(f)$) were derived.  
Magnitude-squared coherence  was computed alongside each FRF estimate as a measure of reliability at each frequency bin.
For descriptive purposes, the dominant (highest magnitude) peak was identified per posture, excitation direction, and response channel, and is reported as peak frequency and peak gain in Tables~\ref{tab:peaks_X}--\ref{tab:peaks_Z}. 
Peak gain units depend on the input-output pairing: translational responses yield a dimensionless transmissibility ratio, while rotational responses yield units of deg\,m$^{-1}$s$^2$ and are not directly comparable in magnitude to translational peak gains.

XSens suit collected the body motion in all three dimensions.
However, data processing per input direction (X, Y and Z) focused on the most dominant outputs according to the literature \cite{paddan1988transmission,paddan1988transmissionII}.
So, we assessed FRFs per body segment for X and Pitch for the X excitation signal; Z and Pitch for the Z excitation signal; and Y, Roll, and Yaw for the Y excitation signal.
Hence, 7 FRFs in total per body segment. 

\subsection{Statistical analysis} \label{sec:Statistical analysis}

Linear mixed-effects (LME) models were used to analyze the FRF data, since each subject contributed multiple measurements across frequency bins and responses. 

\subsubsection*{Dependent variable and fixed effects}

The dependent variable in all models was the log-transformed FRF magnitude ($H_{\log}$) at each frequency bin and for each response and subject. 
Responses are denoted $\mathrm{Body}_i$, where $\mathrm{Body} \in \{\mathrm{head}, \mathrm{trunk}, \mathrm{pelvis}\}$ and $i \in \{X, Y, Z, \mathrm{Roll}, \mathrm{Yaw}, \mathrm{Pitch}_X, \mathrm{Pitch}_Z\}$. 
Pitch FRF was assessed under both $X$- and $Z$-axis excitation as mentioned.  
All other responses were each assessed under a single excitation axis. 
Pelvis translational responses ($\mathrm{pelvis}_X$, $\mathrm{pelvis}_Y$, $\mathrm{pelvis}_Z$) were excluded due to data-quality concerns in Experiment 2, giving 18 responses in total: 7 for head, 7 for trunk, and 4 for pelvis ($\mathrm{Pitch}_X$, $\mathrm{Pitch}_Z$, Roll, Yaw only).

The fixed effects describe the systematic and population-level relationships. 
For RQ1, these are the effect of \textit{Experiment} (Experiment 1 vs.\ Experiment 2), the effect of \textit{Response} ($\mathrm{Body}_i$), and the effect of \textit{Frequency}. 
For RQ2, Experiment is replaced by \textit{Condition} (posture: NO, LU, FL, NT). 
\textit{Log-transformed input PSD} ($PSD_{\log}$) was included as a covariate in all models to account for bin-to-bin variation in excitation energy.
The reference level for Response was \texttt{head\_Pitch\_X} (head pitch under fore-aft excitation), which consistently showed the largest peak magnitude across all postures and both experiments (Tables~\ref{tab:peaks_X}--\ref{tab:peaks_Z}), making it a natural baseline against which the relative magnitude of other response directions can be assessed. 
For RQ2, the reference level for Condition was the normal erect posture (NO), as this represents the most neutral seated position and served as the baseline from which the other three postures deviate by a single factor each (leg position, tablet task, or trunk lean with tablet).

\subsubsection*{Random effects}

The random effects account for the fact that the same subject contributes many observations. 
Without random effects, the model would treat all observations as independent, which would underestimate uncertainty and inflate false-positive rates. 
Three random effects were included for each subject:

\begin{itemize}
    \item A random intercept: allowing each subject's overall FRF magnitude to differ from the population average.
    \item A random slope for Body segment (head, pelvis, trunk): allowing subjects to differ in how their FRF magnitude varies across the three body segments. Body segment was used as a coarser grouping rather than fitting a separate random slope per individual response ($\mathrm{Body}_i$), since the number of subjects (32 for RQ1 and 28 for RQ2) is insufficient to reliably estimate 18 separate random slopes.
    \item A random slope for Frequency: allowing subjects to differ in how their FRF magnitude changes with frequency.
\end{itemize}

\subsubsection*{Coherence weighting}

Magnitude-squared coherence between the excitation and response signals reflects the reliability of each individual FRF estimate at each frequency bin. 
A low coherence value indicates that the FRF estimate at that bin is noisy and should be trusted less. 
So, coherence values were introduced as observation weighting for the responses, flooring them at 0.05 to prevent near-zero values from effectively discarding observations entirely.
Entering coherence as a fixed effect confounds measurement reliability with genuine experimental effects, as reliability can vary systematically between experiments or postures. 
Adding it as weighting avoids this by ensuring less reliable estimates contribute proportionally less to the fixed-effect estimates without altering their meaning. The online supplementary material includes a sensitivity analysis comparing both approaches.


\subsubsection*{RQ1: Effect of the excitation signal}

RQ1 compares Experiment 1 and Experiment 2 under the matched erect posture (NO) to determine whether differences in the excitation spectrum affect the estimated FRF. 
The comparison was restricted to NO because this was the only posture common to both experiments. 
Sixteen subjects, randomly selected, were used from each experiment, giving equal participant numbers ($N=32$ total, between-subjects) as required in between-subject comparisons.

The statistical model selected for this analysis was:

\begin{equation}
\begin{split}
H_{\log} \sim PSD_{\log} + \mathrm{Response} * \mathrm{Experiment} + \\
\mathrm{Frequency} * \mathrm{Experiment} + \mathrm{Frequency}^2 * \mathrm{Experiment} \\
+ (1 + \mathrm{Body} + \mathrm{Frequency} \mid \mathrm{Subject}), \\
\mathrm{weights} = \mathrm{Coherence}
\label{eq:rq1_final}
\end{split}
\end{equation}

The Response$\times$Experiment interaction tests whether the two excitation spectra (i.e., \textit{Experiment})  affect some response ($\mathrm{Body}_i$) more than others. 
The \textit{Frequency}$\times$\textit{Experiment} and \textit{Frequency}$^2\times$\textit{Experiment} interactions test whether the \textit{Experiment} effect varies across the frequency range.

\textit{Frequency} was included as a continuous quadratic term rather than a categorical variable. 
This was necessary because Experiment 1 and Experiment 2 were sampled at different frequency resolutions with no shared frequency bins (confirmed by the diagnostic in the online supplementary material), making a categorical frequency variable perfectly collinear with \textit{Experiment}. 
The quadratic form (\textit{Frequency}$^{2}$) was chosen because seat-to-body FRF magnitude shows resonance-like curvature over the measured frequency range, and a second-order polynomial is the minimal form able to capture this shape. 
Both the linear and quadratic terms were retained, since dropping the linear term would force any fitted peak to sit exactly at the mean frequency -- an arbitrary constraint with no biomechanical justification.

A sequence of progressively more complex models was fitted and compared using likelihood-ratio tests and AIC to confirm that each added term improved model fit. 
These comparisons are reported in Table~\ref{tab:lrt_combined} (Appendix~\ref{sec:appendix_model_selection}).
The final model was re-fit by restricted maximum likelihood (REML) for reporting. 
REML provides less biased variance-component estimates than maximum likelihood (ML), which was used only for the model comparison sequence since likelihood-ratio tests require ML-fitted models.

\subsubsection*{RQ2: Effect of posture}

RQ2 uses Experiment 2 only ($N=28$ subjects), comparing FRFs across four postures: NO (erect, normal -- reference), LU (erect, leg up), NT (erect, with tablet), and FL (forward lean, with tablet). 

The statistical model selected for this analysis was:

\begin{equation}
\begin{split}
H_{\log} \sim PSD_{\log} + \mathrm{Response} * \mathrm{Condition} + \\
\mathrm{Frequency_{cat}} * \mathrm{Condition} \\
+ (1 + \mathrm{Body} + \mathrm{Frequency} \mid \mathrm{Subject}), \\
\mathrm{weights} = \mathrm{Coherence}
\label{eq:rq2_final}
\end{split}
\end{equation}

The \textit{Response}$\times$\textit{Condition} interaction tests whether posture affects some response more than others. 
The \textit{Frequency}$_{cat}\times$\textit{Condition} interaction tests whether posture effects vary across the frequency range.

Unlike RQ1, frequency was treated as a categorical fixed effect (\textit{Frequency}$_{cat}$, 27 bins) rather than a continuous polynomial. 
This is possible because all four postures were recorded with the same excitation signal and identical frequency bins (confirmed by the diagnostic in the online supplementary material). 
With a shared frequency grid, each bin can be estimated separately without assuming any particular functional shape.

A sequence of progressively more complex models was compared before arriving at the final model (Table~\ref{tab:lrt_combined}, Appendix~\ref{sec:appendix_model_selection}). 
The final model was re-fit by REML for reporting.

\subsubsection*{Effect size}

Cohen's $f^2$ was computed for each fixed-effect block to quantify practical effect size alongside statistical significance. 
For mixed-effects models, $f^2$ was calculated using the marginal $R^2$ approach of \citet{nakagawa2013general}:

\begin{equation}
f^2 = \frac{R^2_{m,\text{full}} - R^2_{m,\text{reduced}}}
           {1 - R^2_{m,\text{full}}}
\end{equation}

\noindent where $R^2_{m,\text{full}}$ is the marginal $R^2$ of the final model and $R^2_{m,\text{reduced}}$ is the marginal $R^2$ of the model refitted without the block of interest. Marginal $R^2$ captures variance explained by fixed effects only, excluding random effects. 
Effect sizes were interpreted following \citet{cohen1988}: small ($f^2 \geq 0.02$), medium ($f^2 \geq 0.15$), and large ($f^2 \geq 0.35$). 
Response ($\mathrm{Body}_i$) was excluded from this analysis as its $f^2$ reflects structural differences in physical units across translational and rotational response rather than a substantive effect size.

%% file: 03_Results.tex
\section{Results} \label{sec:results}

Results are presented separately for the two research questions. 
For RQ1, the effect of the excitation signal is assessed by comparing Experiment 1 versus Experiment 2 under matched posture (normal erect - NO); for RQ2, the effect of posture is assessed across the four postures recorded in Experiment 2 (NO, NT, LU, FL). 

\subsection{RQ1: Effect of the excitation signal}

\begin{figure*}
    \centering
    \includegraphics[width=\linewidth]{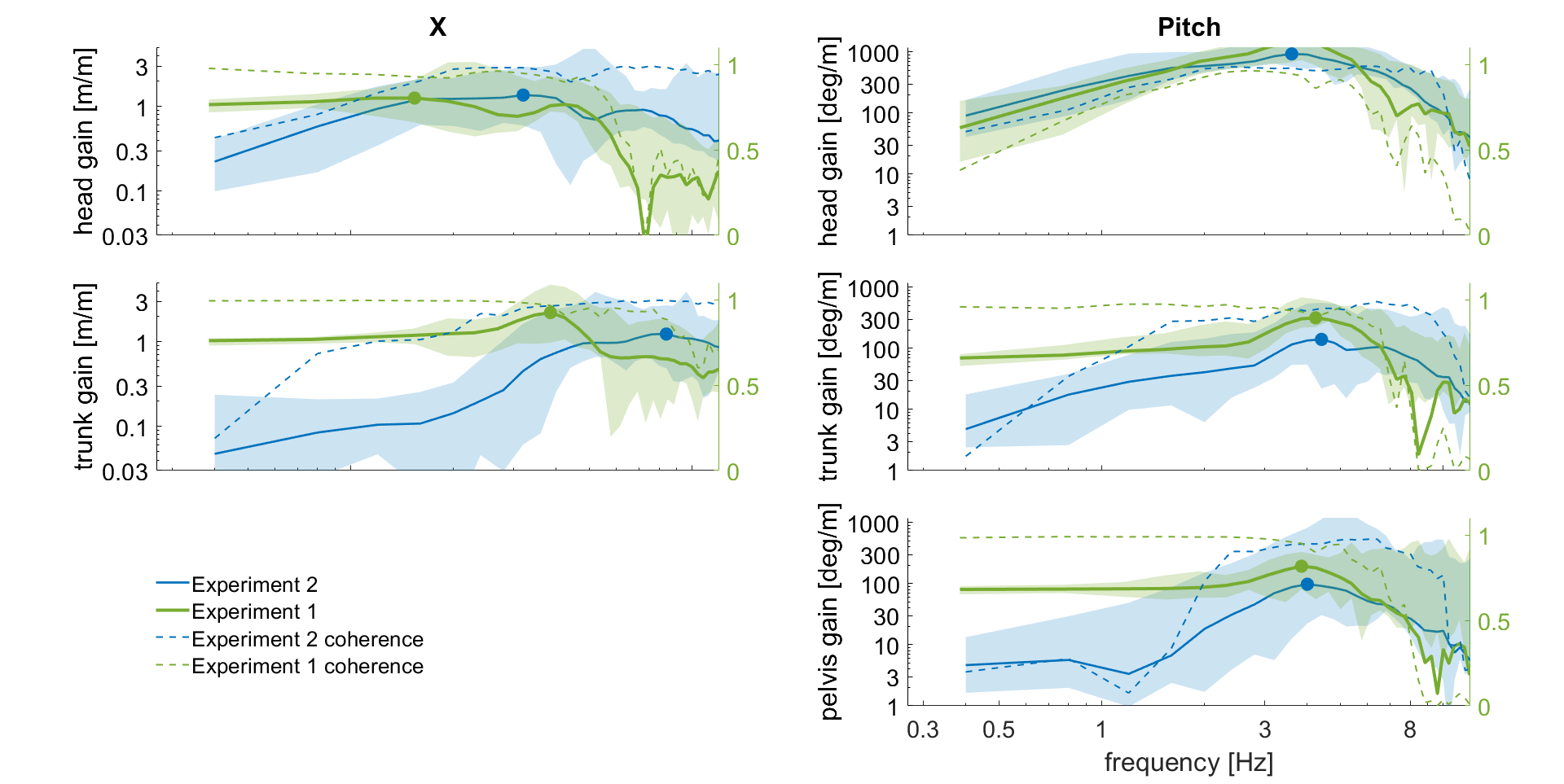}
    \caption{Average seat-to-head/torso/pelvis FRF for Experiment 1 and Experiment 2 under the matched erect normal posture, $X$-axis excitation. Shaded regions indicate the minimum--maximum range across subjects. Dotted lines show magnitude-squared coherence per experiment.}
    \label{fig:Exp1vsExp2_X}
\end{figure*}

\begin{figure*}
    \centering
    \includegraphics[width=\linewidth]{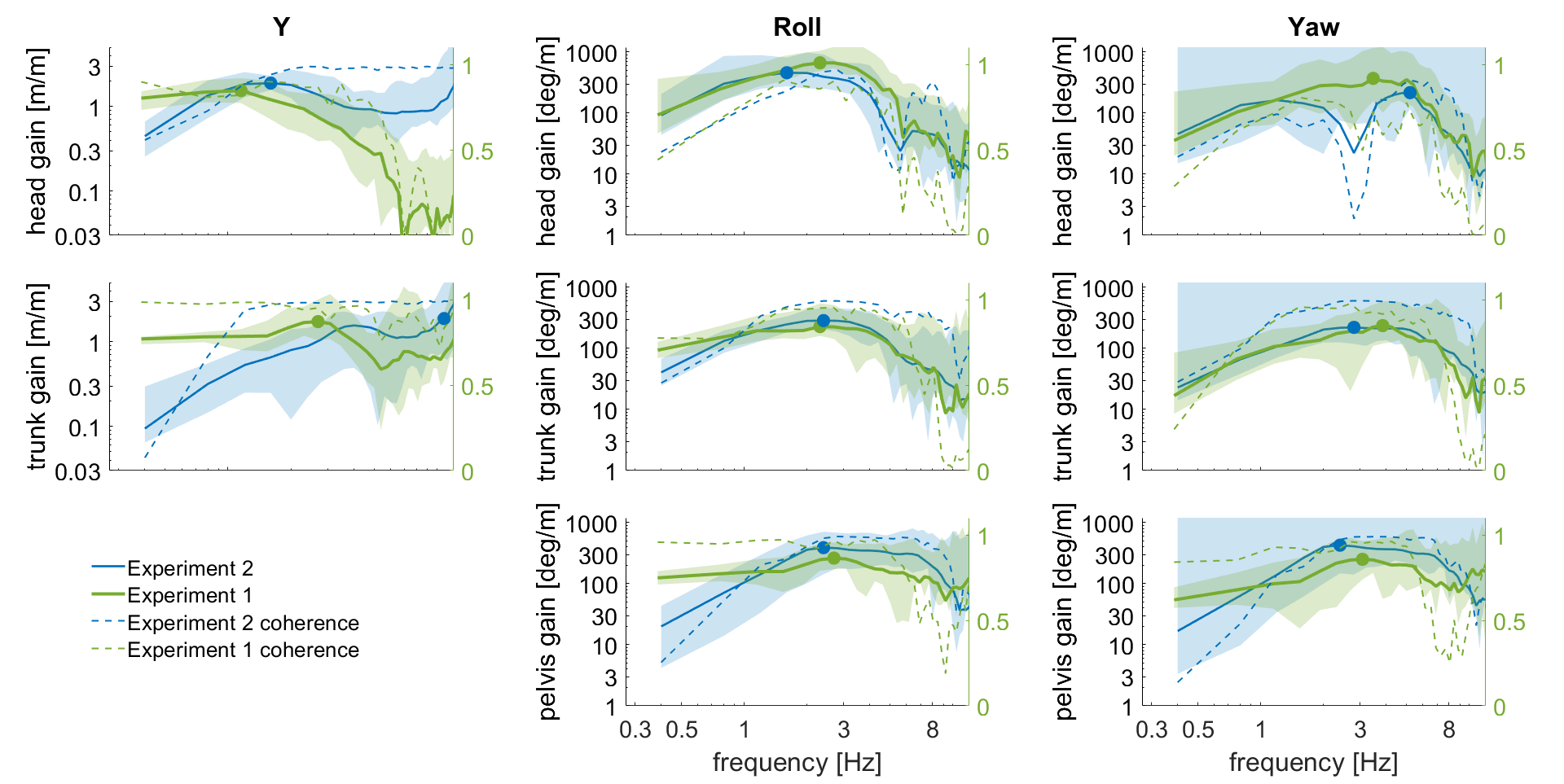}
    \caption{Average seat-to-head/torso/pelvis FRF for Experiment 1 and Experiment 2 under the matched erect normal posture, $Y$-axis excitation. Shaded regions indicate the minimum--maximum range across subjects. Dotted lines show magnitude-squared coherence per experiment.}
    \label{fig:Exp1vsExp2_Y}
\end{figure*}

\begin{figure*}
    \centering
    \includegraphics[width=\linewidth]{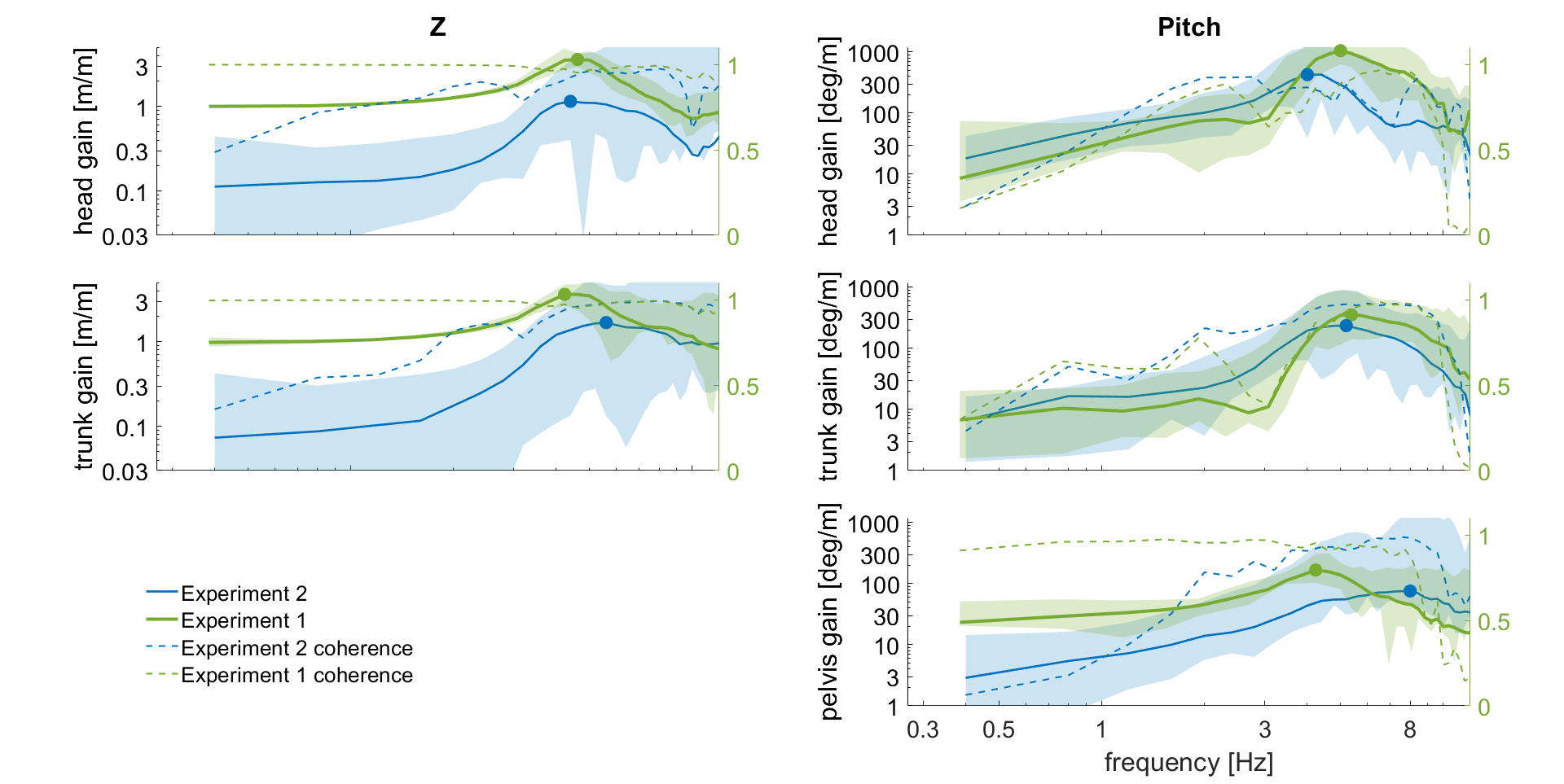}
    \caption{Average seat-to-head/torso/pelvis FRF for Experiment 1 and Experiment 2 under the matched erect normal posture, $Z$-axis excitation. Shaded regions indicate the minimum--maximum range across subjects. Dotted lines show magnitude-squared coherence per experiment.}
    \label{fig:Exp1vsExp2_Z}
\end{figure*}

Figures~\ref{fig:Exp1vsExp2_X}, \ref{fig:Exp1vsExp2_Y}, and \ref{fig:Exp1vsExp2_Z} show the average seat-to-head, seat-to-trunk, and seat-to-pelvis FRFs for Experiment 1 and Experiment 2 under the matched erect posture (NO), with shaded min--max ranges and coherence overlaid. 
In the statistical model (Table~\ref{tab:rq1_main}), the \textit{Experiment} main effect was significant ($\beta=-1.048$, $p<0.001$), evaluated at the reference \textit{Response} and \textit{Frequency} level. 
The \textit{Experiment}$\times$\textit{Frequency} interaction was significant for the linear term ($\beta=-0.622$, $p<0.001$) but not for the quadratic term ($\beta=-0.008$, $p=0.608$), indicating that the divergence between experiments grows linearly with frequency without additional curvature.


\begin{table}[H]
\centering
\footnotesize
\caption{Final interaction model (RQ1) -- main effects and \textit{Experiment}$\times$\textit{Response} and \textit{Experiment}$\times$\textit{Frequency} interaction terms. Grey shading and bold $p$-values indicate significant terms ($p<0.05$). Reference level: \texttt{head\_Pitch\_X} (absorbed into intercept); reference experiment: Experiment~2.} 
\label{tab:rq1_main}
\begin{tabular}{lrrr}
\toprule
Term & $\beta$ & SE & $p$ \\
\midrule
\rowcolor{gray!10}(Intercept)      & $-2.697$ & 0.116 & $\mathbf{<0.001}$ \\
\midrule
\multicolumn{4}{l}{\textit{Response (reference: head\_Pitch\_X)}} \\
head\_Pitch\_Z   & 0.034  & 0.047 & 0.467 \\
\rowcolor{gray!10}  head\_Roll       & 1.531  & 0.045 & \cellcolor{gray!10}$\mathbf{<0.001}$ \\
\rowcolor{gray!10}head\_X          & 1.338  & 0.045 & \cellcolor{gray!10}$\mathbf{<0.001}$ \\
head\_Y          & $-0.008$ & 0.049 & 0.875 \\
\rowcolor{gray!10}head\_Yaw        & 0.422  & 0.048 & \cellcolor{gray!10}$\mathbf{<0.001}$ \\
\rowcolor{gray!10}head\_Z          & 0.958  & 0.045 & \cellcolor{gray!10}$\mathbf{<0.001}$ \\
\rowcolor{gray!10}pelvis\_Pitch\_X & 5.824  & 0.098 & \cellcolor{gray!10}$\mathbf{<0.001}$ \\
\rowcolor{gray!10}pelvis\_Pitch\_Z & 5.895  & 0.094 & \cellcolor{gray!10}$\mathbf{<0.001}$ \\
\rowcolor{gray!10}pelvis\_Roll     & 1.524  & 0.086 & \cellcolor{gray!10}$\mathbf{<0.001}$ \\
\rowcolor{gray!10}pelvis\_Yaw      & 0.421  & 0.088 & \cellcolor{gray!10}$\mathbf{<0.001}$ \\
\rowcolor{gray!10}trunk\_Pitch\_X  & 5.791  & 0.082 & \cellcolor{gray!10}$\mathbf{<0.001}$ \\
\rowcolor{gray!10}trunk\_Pitch\_Z  & 5.829  & 0.081 & \cellcolor{gray!10}$\mathbf{<0.001}$ \\
\rowcolor{gray!10}trunk\_Roll      & 5.374  & 0.087 & \cellcolor{gray!10}$\mathbf{<0.001}$ \\
\rowcolor{gray!10}trunk\_X         & 1.735  & 0.078 & \cellcolor{gray!10}$\mathbf{<0.001}$ \\
\rowcolor{gray!10}trunk\_Y         & 6.524  & 0.081 & \cellcolor{gray!10}$\mathbf{<0.001}$ \\
\rowcolor{gray!10}trunk\_Yaw       & 7.688  & 0.093 & \cellcolor{gray!10}$\mathbf{<0.001}$ \\
\rowcolor{gray!10}trunk\_Z         & 1.252  & 0.078 & \cellcolor{gray!10}$\mathbf{<0.001}$ \\
\midrule
\multicolumn{4}{l}{\textit{Experiment (reference: Experiment 2)}} \\
\rowcolor{gray!10}Experiment 1     & $-1.048$ & 0.118 & \cellcolor{gray!10}$\mathbf{<0.001}$ \\
\midrule
\multicolumn{4}{l}{\textit{Covariates}} \\
\rowcolor{gray!10}LogInputPSD      & $-0.366$ & 0.021 & \cellcolor{gray!10}$\mathbf{<0.001}$ \\
\rowcolor{gray!10}Frequency\_Hz\_c & 0.127  & 0.030 & \cellcolor{gray!10}$\mathbf{<0.001}$ \\
\rowcolor{gray!10}Frequency\_Hz\_c2 & $-0.258$ & 0.010 & \cellcolor{gray!10}$\mathbf{<0.001}$ \\
\midrule
Term & $\beta$ & SE & $p$ \\
\midrule
\multicolumn{4}{l}{\textit{Response$\times$Experiment (reference: Experiment 2)}} \\
\rowcolor{gray!10}head\_Pitch\_Z:Experiment1  & $-0.253$ & 0.073 & $\mathbf{<0.001}$ \\
\rowcolor{gray!10}head\_Roll:Experiment1      & $-0.599$ & 0.070 & \cellcolor{gray!10}$\mathbf{<0.001}$ \\
head\_X:Experiment1         & $-0.011$ & 0.068 & 0.868 \\
head\_Y:Experiment1         & $-0.007$ & 0.077 & 0.930 \\
\rowcolor{gray!10}head\_Yaw:Experiment1       & $-0.613$ & 0.076 & \cellcolor{gray!10}$\mathbf{<0.001}$ \\
head\_Z:Experiment1         & $-0.025$ & 0.068 & 0.711 \\
\rowcolor{gray!10}pelvis\_Pitch\_X:Experiment1 & 0.292   & 0.139 & \textbf{0.035} \\
\rowcolor{gray!10}pelvis\_Pitch\_Z:Experiment1 & 0.298   & 0.133 & \textbf{0.025} \\
\rowcolor{gray!10}pelvis\_Roll:Experiment1    & 0.250   & 0.124 & \textbf{0.044} \\
pelvis\_Yaw:Experiment1     & $-0.140$ & 0.128 & 0.273 \\
\rowcolor{gray!10}trunk\_Pitch\_X:Experiment1 & 0.309   & 0.120 & \textbf{0.010 }\\
trunk\_Pitch\_Z:Experiment1 & 0.216   & 0.118 & 0.067 \\
\rowcolor{gray!10}trunk\_Roll:Experiment1     & 0.700   & 0.125 & \cellcolor{gray!10}$\mathbf{<0.001}$ \\
\rowcolor{gray!10}trunk\_X:Experiment1        & $-1.057$ & 0.113 & \cellcolor{gray!10}$\mathbf{<0.001}$ \\
\rowcolor{gray!10}trunk\_Y:Experiment1        & 0.797   & 0.117 & \cellcolor{gray!10}$\mathbf{<0.001}$ \\
\rowcolor{gray!10}trunk\_Yaw:Experiment1      & $-0.695$ & 0.126 & \cellcolor{gray!10}$\mathbf{<0.001}$ \\
\rowcolor{gray!10}trunk\_Z:Experiment1        & 0.903   & 0.112 & \cellcolor{gray!10}$\mathbf{<0.001}$ \\
\midrule
\multicolumn{4}{l}{\textit{Frequency$\times$Experiment (reference: Experiment 2)}} \\
\rowcolor{gray!10}Frequency:Experiment1  & $-0.622$ & 0.048 & $\mathbf{<0.001}$ \\
Frequency\_2:Experiment1 & $-0.008$ & 0.015 & 0.608 \\
\end{tabular}
\end{table}

\textit{Experiment}$\times$\textit{Response} interaction terms were significant for 12 of 17 responses (Table~\ref{tab:rq1_main}). Head\_Pitch\_Z ($\beta=-0.253$, $p<0.001$), head\_Roll ($\beta=-0.599$, $p<0.001$), and head\_Yaw ($\beta=-0.613$, $p<0.001$) showed significant negative interactions, meaning Experiment 1 produced lower FRF magnitude than Experiment 2 for these FRFs.
On the contrary, Pelvis\_Pitch\_X ($\beta=0.292$, $p=0.035$), pelvis\_Pitch\_Z ($\beta=0.298$, $p=0.025$), and pelvis\_Roll ($\beta=0.250$, $p=0.044$) showed significant positive interactions. 
Trunk interaction terms with \textit{Experiment} were the largest in magnitude: trunk\_X showed the largest negative effect ($\beta=-1.057$, $p<0.001$, corresponding to a $65\%$ reduction in Experiment 1 relative to Experiment 2), while trunk\_Z showed the largest positive effect ($\beta=0.903$, $p<0.001$, $147\%$ increase). 
Among rotational channels, trunk\_Roll showed the largest positive effect ($\beta=0.700$, $p<0.001$, $101\%$ increase) and trunk\_Yaw the largest negative effect ($\beta=-0.695$, $p<0.001$, $50\%$ reduction).
Trunk\_Pitch\_X ($\beta=0.309$, $p=0.010$) and trunk\_Y ($\beta=0.797$, $p<0.001$) were also significant. 
Head\_X, head\_Y, head\_Z, pelvis\_Yaw, and trunk\_Pitch\_Z interaction terms with \textit{Experiment} did not reach significance ($p>0.05$).

\subsection{RQ2: Effect of posture}

\begin{figure*}
    \centering
    \includegraphics[width=\linewidth]{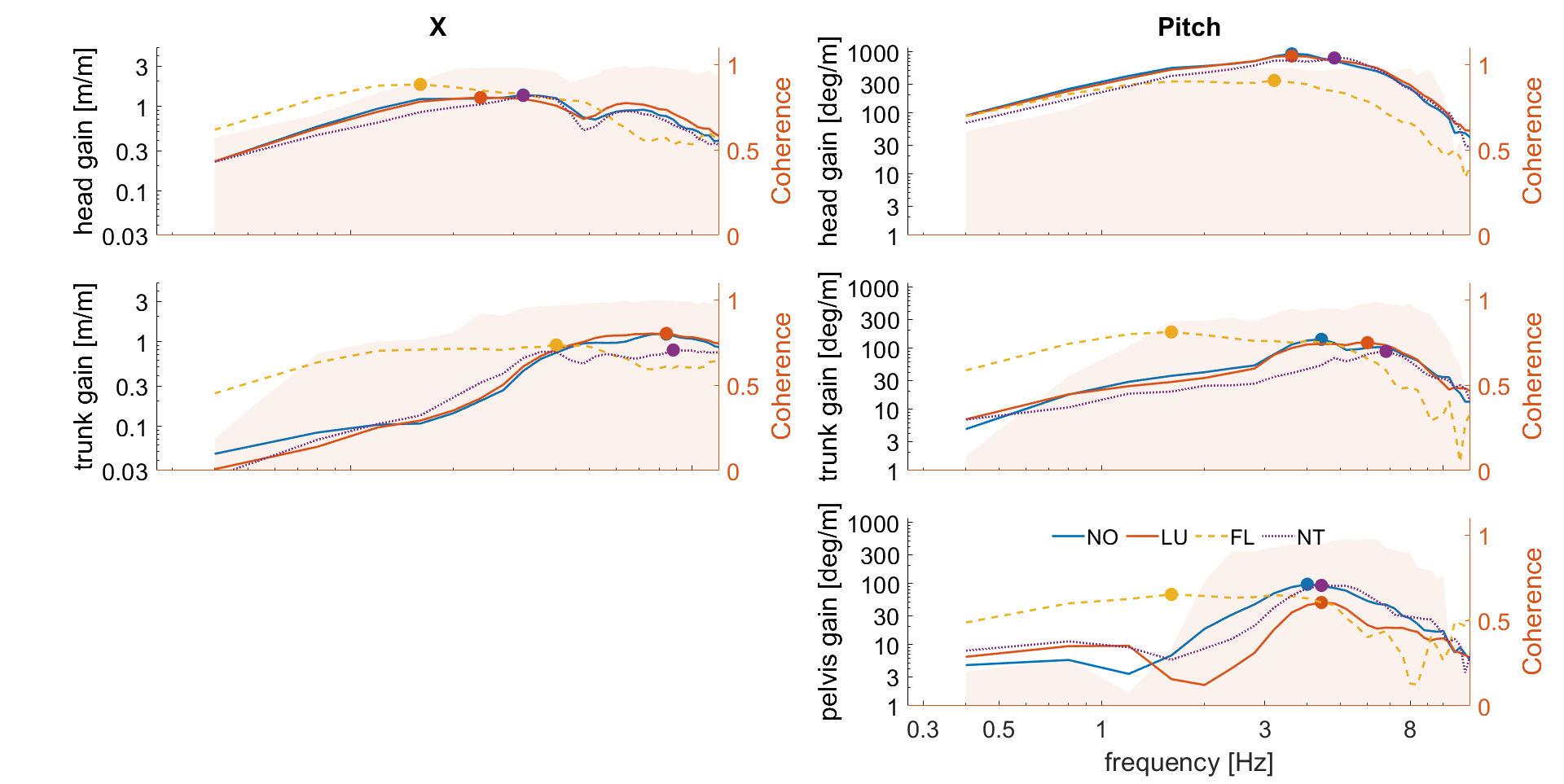}
    \caption{Average seat-to-head/torso/pelvis FRF for the four seated postures under $X$-axis excitation (Experiment 2). Shaded regions indicate the average magnitude-squared coherence across subjects. Dots mark the dominant peak frequency and magnitude for each posture and response channel.}
    \label{fig:frf_X}
\end{figure*}

\begin{figure*}
    \centering
    \includegraphics[width=\linewidth]{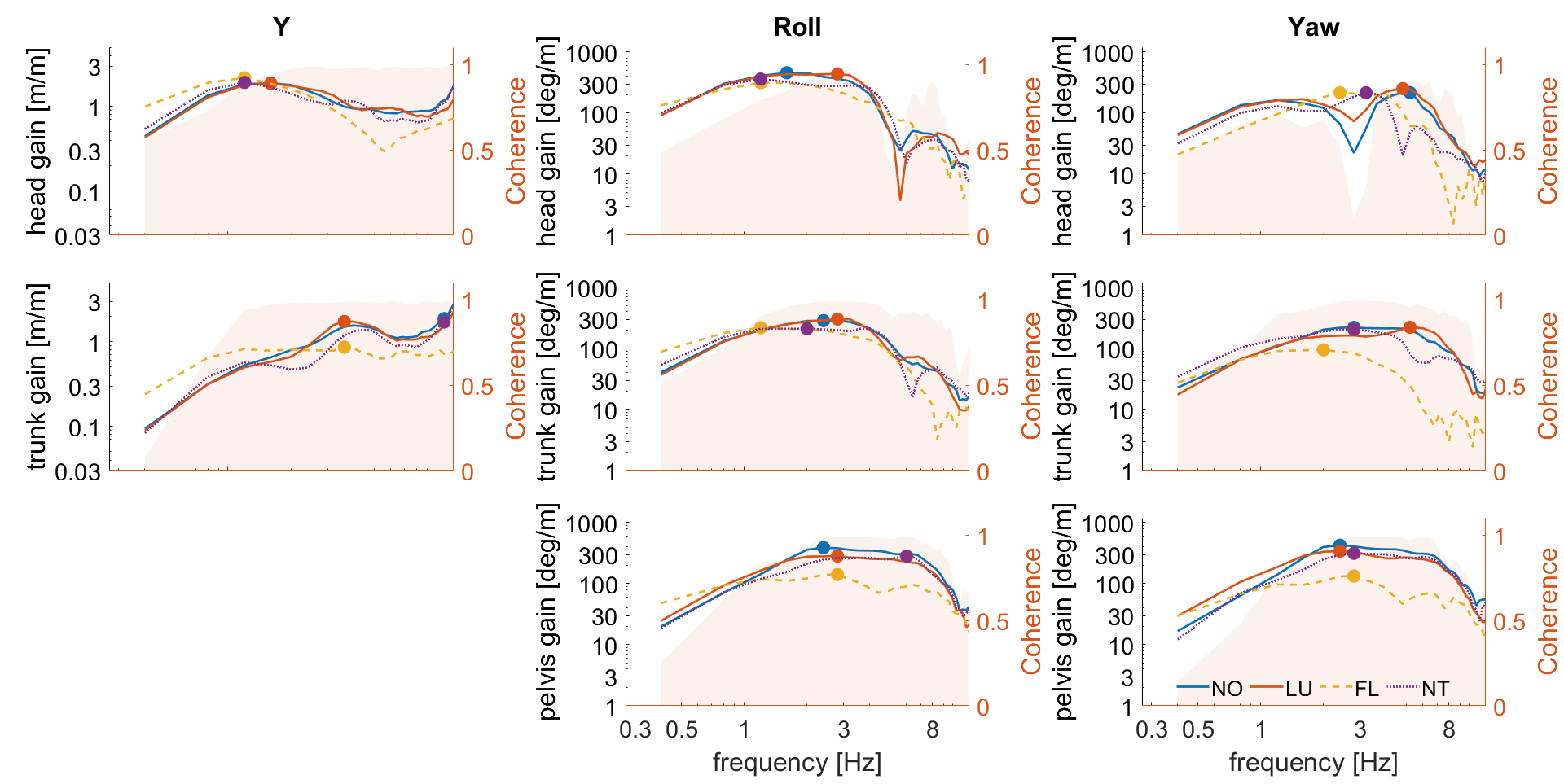}
    \caption{Average seat-to-head/torso/pelvis FRF for the four seated postures under $Y$-axis excitation (Experiment 2). Shaded regions indicate the average magnitude-squared coherence across subjects. Dots mark the dominant peak frequency and magnitude for each posture and response channel.}
    \label{fig:frf_Y}
\end{figure*}

\begin{figure*}
    \centering
    \includegraphics[width=\linewidth]{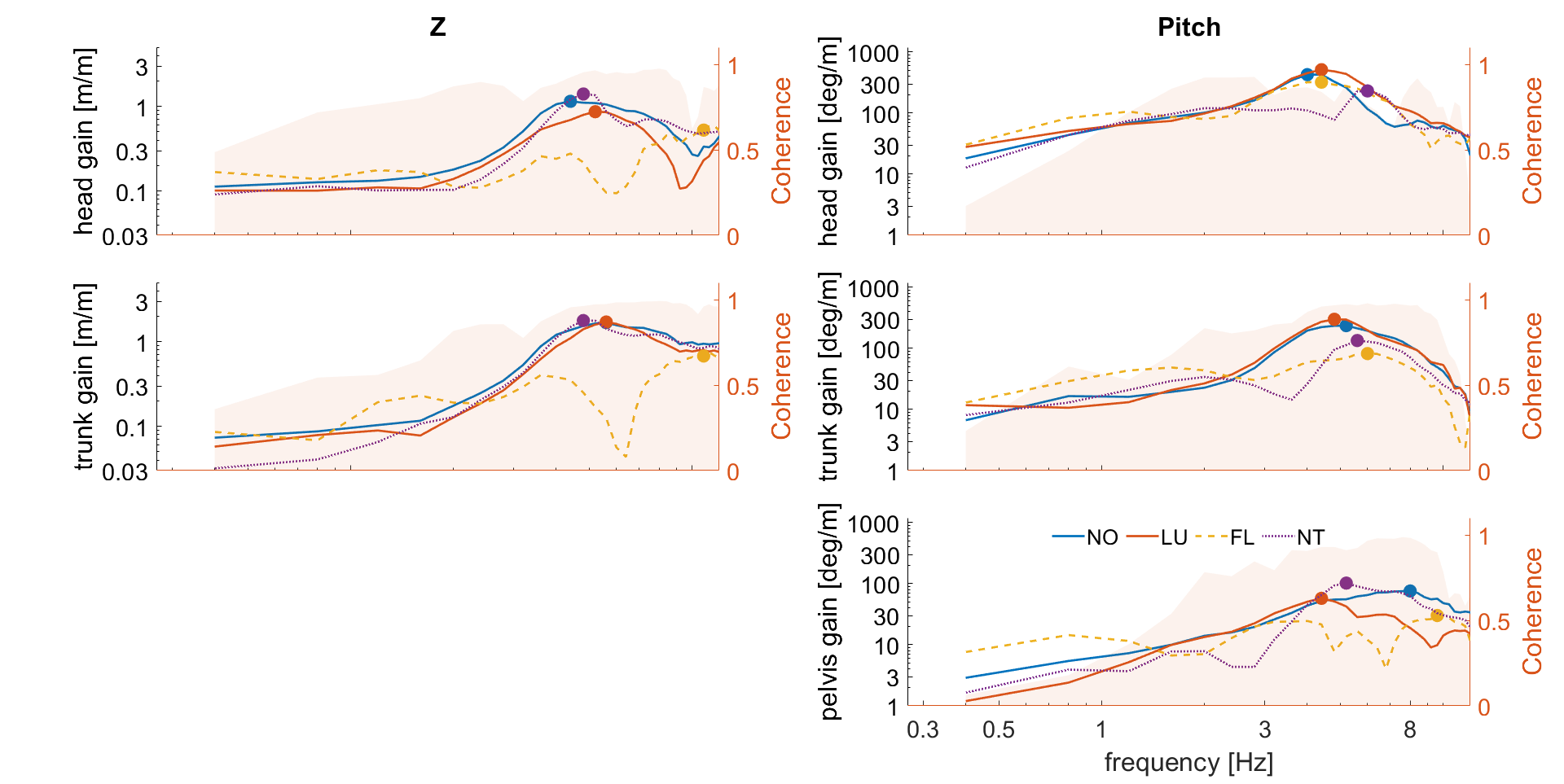}
    \caption{Average seat-to-head/torso/pelvis FRF for the four seated postures under $Z$-axis excitation (Experiment 2). Shaded regions indicate the average magnitude-squared coherence across subjects. Dots mark the dominant peak frequency and magnitude for each posture and response channel.}
    \label{fig:frf_Z}
\end{figure*}

Figures~\ref{fig:frf_X}, \ref{fig:frf_Y}, and \ref{fig:frf_Z} show the estimated seat-to-head, seat-to-trunk, and seat-to-pelvis FRFs for the $X$, $Y$, and $Z$ excitation directions respectively, with all four postures overplotted. 
Tables~\ref{tab:peaks_X}, \ref{tab:peaks_Y}, and \ref{tab:peaks_Z} (Appendix \ref{sec: appendix Peak frequency and magnitude}) report the dominant peak frequency and magnitude per posture and response.

For $X$ excitation, peak frequencies ranged from 1.6--3.2~Hz for Head~X, 3.2--4.8~Hz for Head~Pitch, 4.0--8.8~Hz for Trunk~X, 1.6--6.8~Hz for Trunk~Pitch, and 1.6--4.4~Hz for Pelvis~Pitch across postures. The largest peak-magnitude difference was in Head~Pitch, ranging from 343.16~deg/m (FL) to 933.18~deg/m (NO).

For $Y$ excitation, peak frequencies ranged from 1.2--1.6~Hz for Head~Y, 1.2--2.8~Hz for Head~Roll, 2.4--5.2~Hz for Head~Yaw, 3.6--10.8~Hz for Trunk~Y, 1.2--2.8~Hz for Trunk~Roll, 2.0--5.2~Hz for Trunk~Yaw, 2.4--6.0~Hz for Pelvis~Roll, and 2.4--2.8~Hz for Pelvis~Yaw. The largest peak-magnitude difference was in Pelvis~Yaw, ranging from 133.41~deg/m (FL) to 427.13~deg/m (NO).

For $Z$ excitation, peak frequencies ranged from 4.4--10.8~Hz for Head~Z, 4.0--6.0~Hz for Head~Pitch, 4.8--10.8~Hz for Trunk~Z, 5.2--6.0~Hz for Trunk~Pitch, and 4.4--9.6~Hz for Pelvis~Pitch. The largest peak-magnitude difference was in Head~Pitch, ranging from 231.22~deg/m (NT) to 513.54~deg/m (LU).

In the statistical model (Table~\ref{tab:rq2_main}), the \textit{Condition} main effects were significant for FL ($\beta=0.540$, $p<0.001$) and LU ($\beta=0.420$, $p<0.001$), but not for NT ($\beta=-0.074$, $p=0.419$), evaluated at the reference \textit{Response} and \textit{Frequency} level.

\textit{Condition}$\times$\textit{Response} interaction terms for all significant terms are reported in Table~\ref{tab:rq2_main}. 
For LU, significant interactions were predominantly negative across most responses, with the sole exception of head\_Pitch\_Z ($\beta=0.130$, $p=0.011$), which was positive. 
The largest negative effect was trunk\_X ($\beta=-0.676$, $p<0.001$, corresponding to a $49\%$ 
reduction) and trunk\_Yaw ($\beta=-0.541$, $p<0.001$, $42\%$ reduction), the latter being the largest among 
rotational channels.
For FL, significant interactions were all negative, with trunk\_Pitch\_X showing the largest effect ($\beta=-0.556$, $p<0.001$). 
For NT, significant interactions included positive effects for head\_Pitch\_Z ($\beta=0.162$, $p=0.003$), head\_Z ($\beta=0.252$, $p<0.001$), head\_Roll ($\beta=0.120$, $p=0.017$), head\_X ($\beta=0.133$, $p=0.010$), and pelvis\_Pitch\_X ($\beta=0.149$, $p=0.040$), alongside significant negative effects for trunk\_Yaw ($\beta=-0.472$, $p<0.001$) and trunk\_Pitch\_Z 
($\beta=-0.139$, $p=0.021$); the remaining terms were not significant ($p>0.05$).

\textit{Condition}$\times$\textit{Frequency}$_{cat}$ interaction terms were not significant for LU or NT at any frequency bin ($p>0.05$ throughout). For FL, terms were significant and negative from 2.4--10.8~Hz (with two exceptions at 4.4~Hz and 5.6~Hz where $p>0.05$), indicating a systematic reduction in FRF magnitude across the upper frequency range under the forward-lean posture.

\begin{table*}[h!]
\centering
\footnotesize
\caption{Final interaction model (RQ2) -- \textit{Condition} and \textit{Response} main effects, and \textit{Condition}$\times$\textit{Response} interaction terms. Non-significant interaction terms are included where the \textit{Condition}$\times$\textit{Response} showed significance for at least one other posture. Grey shading and bold $p$-values indicate significant terms ($p<0.05$). Reference level: \texttt{head\_Pitch\_X} (absorbed into intercept); reference posture: NO. \textit{Frequency}$_{cat}$ main effects (27 levels) and \textit{Condition}$\times$\textit{Frequency}$_{cat}$ (except for FL between 2.4--10.8~Hz) interaction terms reported in supplementary material.}
\label{tab:rq2_main}
\begin{small}
\begin{tabular}{lrrr|lrrr}
\toprule
 Term & $\beta$ & SE & $p$ & Term & $\beta$ & SE & $p$ \\
\midrule
\multicolumn{4}{l|}{\textit{Fixed Effects}} & \multicolumn{4}{l}{\textit{Condition$\times$Response (Grouped by Condition)}}  \\
\hline
\cellcolor{gray!10}(Intercept)& \cellcolor{gray!10}$-4.088$ & \cellcolor{gray!10}0.161 & \cellcolor{gray!10}$\mathbf{<0.001}$ & \cellcolor{gray!10}FL:head\_Pitch\_Z & \cellcolor{gray!10}$-0.158$ & \cellcolor{gray!10}0.053 & \cellcolor{gray!10}\textbf{0.003}\\ 
\cline{1-4}
\multicolumn{4}{l|}{\textit{Condition (reference: NO)}} & \cellcolor{gray!10}FL:head\_Roll & \cellcolor{gray!10}$-0.279$ & \cellcolor{gray!10}0.050 & \cellcolor{gray!10}$\mathbf{<0.001}$ \\
\cellcolor{gray!10}FL & \cellcolor{gray!10}0.540  &\cellcolor{gray!10}0.091 & \cellcolor{gray!10}$\mathbf{<0.001}$ & \cellcolor{gray!10}FL:head\_X & \cellcolor{gray!10}$-0.193$ & \cellcolor{gray!10}0.050 & \cellcolor{gray!10}$\mathbf{<0.001}$ \\
\cellcolor{gray!10}LU & \cellcolor{gray!10}0.420  & \cellcolor{gray!10}0.090 & \cellcolor{gray!10}$\mathbf{<0.001}$ & \cellcolor{gray!10}FL:head\_Y & \cellcolor{gray!10}$-0.253$ & \cellcolor{gray!10}0.056 & \cellcolor{gray!10}$\mathbf{<0.001}$ \\
NT & $-0.074$ & 0.092 & 0.419 & \cellcolor{gray!10}FL:head\_Yaw & \cellcolor{gray!10}$-0.490$ & \cellcolor{gray!10}0.055 & \cellcolor{gray!10}$\mathbf{<0.001}$ \\
\cline{1-4}
\multicolumn{4}{l|}{\textit{Response (reference: head\_Pitch\_X)}} & FL:head\_Z & $-0.085$ & 0.051 & 0.093 \\
\cellcolor{gray!10}head\_Pitch\_Z   & \cellcolor{gray!10}0.109  & \cellcolor{gray!10}0.038 & \cellcolor{gray!10}\textbf{0.004} & FL:pelvis\_Pitch\_X & $-0.112$ & 0.074 & 0.130 \\
\cellcolor{gray!10}head\_Roll       & \cellcolor{gray!10}1.540  & \cellcolor{gray!10}0.035 & \cellcolor{gray!10}$\mathbf{<0.001}$  & \cellcolor{gray!10}FL:pelvis\_Pitch\_Z & \cellcolor{gray!10}$-0.145$ & \cellcolor{gray!10}0.068 & \cellcolor{gray!10}\textbf{0.033} \\
\cellcolor{gray!10}head\_X           & \cellcolor{gray!10}1.336  & \cellcolor{gray!10}0.036 & \cellcolor{gray!10}$\mathbf{<0.001}$ & \cellcolor{gray!10}FL:pelvis\_Roll & \cellcolor{gray!10}$-0.237$ & \cellcolor{gray!10}0.050 & \cellcolor{gray!10}$\mathbf{<0.001}$ \\
\cellcolor{gray!10}head\_Y           & \cellcolor{gray!10}$-0.160$ &\cellcolor{gray!10}0.040 & \cellcolor{gray!10}$\mathbf{<0.001}$ & \cellcolor{gray!10}FL:pelvis\_Yaw & \cellcolor{gray!10}$-0.344$ &\cellcolor{gray!10}0.055 & \cellcolor{gray!10}$\mathbf{<0.001}$ \\
\cellcolor{gray!10}head\_Yaw        & \cellcolor{gray!10}0.321  & \cellcolor{gray!10}0.038 & \cellcolor{gray!10}$\mathbf{<0.001}$  & \cellcolor{gray!10}FL:trunk\_Pitch\_X & \cellcolor{gray!10}$-0.556$ & \cellcolor{gray!10}0.062 & \cellcolor{gray!10}$\mathbf{<0.001}$ \\
\cellcolor{gray!10}head\_Z           & \cellcolor{gray!10}0.907  & \cellcolor{gray!10}0.036 & \cellcolor{gray!10}$\mathbf{<0.001}$ & \cellcolor{gray!10}FL:trunk\_Pitch\_Z & \cellcolor{gray!10}$-0.310$ & \cellcolor{gray!10}0.061 & \cellcolor{gray!10}$\mathbf{<0.001}$ \\
\cellcolor{gray!10}pelvis\_Pitch\_X & \cellcolor{gray!10}5.839  & \cellcolor{gray!10}0.066 & \cellcolor{gray!10}$\mathbf{<0.001}$  & \cellcolor{gray!10}FL:trunk\_Roll & \cellcolor{gray!10}$-0.327$ & \cellcolor{gray!10}0.073 & \cellcolor{gray!10}$\mathbf{<0.001}$ \\
\cellcolor{gray!10}pelvis\_Pitch\_Z & \cellcolor{gray!10}5.983  & \cellcolor{gray!10}0.062 & \cellcolor{gray!10}$\mathbf{<0.001}$ & \cellcolor{gray!10}FL:trunk\_X & \cellcolor{gray!10}$-0.447$ & \cellcolor{gray!10}0.051 & \cellcolor{gray!10}$\mathbf{<0.001}$ \\
\cellcolor{gray!10}pelvis\_Roll     & \cellcolor{gray!10}1.600  & \cellcolor{gray!10}0.054 & \cellcolor{gray!10}$\mathbf{<0.001}$ & \cellcolor{gray!10}FL:trunk\_Y & \cellcolor{gray!10}$-0.111$ &\cellcolor{gray!10}0.056 & \cellcolor{gray!10}\textbf{0.049} \\
\cellcolor{gray!10}pelvis\_Yaw      & \cellcolor{gray!10}0.286  & \cellcolor{gray!10}0.056 & \cellcolor{gray!10}$\mathbf{<0.001}$  & \cellcolor{gray!10}FL:trunk\_Yaw & \cellcolor{gray!10}$-0.481$ &\cellcolor{gray!10}0.069 & \cellcolor{gray!10}$\mathbf{<0.001}$ \\
\cellcolor{gray!10}trunk\_Pitch\_X  & \cellcolor{gray!10}5.776  & \cellcolor{gray!10}0.049 & \cellcolor{gray!10}$\mathbf{<0.001}$ & \cellcolor{gray!10}FL:trunk\_Z & \cellcolor{gray!10}$-0.191$ & \cellcolor{gray!10}0.051 & \cellcolor{gray!10}$\mathbf{<0.001}$ \\
\cellcolor{gray!10}trunk\_Pitch\_Z  & \cellcolor{gray!10}5.827  & \cellcolor{gray!10}0.048 & \cellcolor{gray!10}$\mathbf{<0.001}$ & \cellcolor{gray!10}LU:head\_Pitch\_Z &  \cellcolor{gray!10}0.130   & \cellcolor{gray!10}0.051 & \cellcolor{gray!10}\textbf{0.011} \\
\cellcolor{gray!10}trunk\_Roll      & \cellcolor{gray!10}5.354  & \cellcolor{gray!10}0.055 & \cellcolor{gray!10}$\mathbf{<0.001}$ & \cellcolor{gray!10}LU:head\_Roll & \cellcolor{gray!10}$-0.485$ & \cellcolor{gray!10}0.049 & \cellcolor{gray!10}$\mathbf{<0.001}$ \\
\cellcolor{gray!10}trunk\_X         & \cellcolor{gray!10}1.808  & \cellcolor{gray!10}0.044 & \cellcolor{gray!10}$\mathbf{<0.001}$ & \cellcolor{gray!10}LU:head\_X & \cellcolor{gray!10}$-0.399$ & \cellcolor{gray!10}0.050 & \cellcolor{gray!10}$\mathbf{<0.001}$ \\
\cellcolor{gray!10}trunk\_Y         & \cellcolor{gray!10}6.577  & \cellcolor{gray!10}0.048 & \cellcolor{gray!10}$\mathbf{<0.001}$ & \cellcolor{gray!10}LU:head\_Y & \cellcolor{gray!10}$-0.422$ & \cellcolor{gray!10}0.055 & \cellcolor{gray!10}$\mathbf{<0.001}$ \\
\cellcolor{gray!10}trunk\_Yaw       & \cellcolor{gray!10}7.215  & \cellcolor{gray!10}0.057 & \cellcolor{gray!10}$\mathbf{<0.001}$ & LU:head\_Yaw &   0.016   & 0.052 & 0.757 \\
\cellcolor{gray!10}trunk\_Z         & \cellcolor{gray!10}1.253  & \cellcolor{gray!10}0.044 & \cellcolor{gray!10}$\mathbf{<0.001}$ & \cellcolor{gray!10}LU:head\_Z & \cellcolor{gray!10}$-0.421$ & \cellcolor{gray!10}0.050 & \cellcolor{gray!10}$\mathbf{<0.001}$ \\
\cline{1-4}
\multicolumn{4}{l|}{\textit{Condition$\times$Frequency$_{cat}$ (selected bins, FL only)}} & \cellcolor{gray!10}LU:pelvis\_Pitch\_X & \cellcolor{gray!10}$-0.302$ & \cellcolor{gray!10}0.071 & \cellcolor{gray!10}$\mathbf{<0.001}$ \\
\cellcolor{gray!10}FL:2.4~Hz  & \cellcolor{gray!10}$-0.189$ & \cellcolor{gray!10}0.096 &\cellcolor{gray!10}\textbf{0.048} & \cellcolor{gray!10}LU:pelvis\_Pitch\_Z & \cellcolor{gray!10}$-0.170$ & \cellcolor{gray!10}0.066 & \cellcolor{gray!10}\textbf{0.010} \\
\cellcolor{gray!10}FL:2.8~Hz  & \cellcolor{gray!10}$-0.241$ &\cellcolor{gray!10}0.096 & \cellcolor{gray!10}\textbf{0.012} & \cellcolor{gray!10}LU:pelvis\_Roll & \cellcolor{gray!10}$-0.506$ & \cellcolor{gray!10}\textbf{0.049} & \cellcolor{gray!10}$\mathbf{<0.001}$ \\
\cellcolor{gray!10}FL:3.2~Hz  & \cellcolor{gray!10}$-0.285$ & \cellcolor{gray!10}0.096 & \cellcolor{gray!10}\textbf{0.003} & LU:pelvis\_Yaw &   0.022   & 0.052 & 0.665 \\
\cellcolor{gray!10}FL:3.6~Hz  & \cellcolor{gray!10}$-0.269$ & \cellcolor{gray!10}0.095 & \cellcolor{gray!10}\textbf{0.005} & \cellcolor{gray!10}LU:trunk\_Pitch\_X & \cellcolor{gray!10}$-0.351$ & \cellcolor{gray!10}0.059 & \cellcolor{gray!10}$\mathbf{<0.001}$ \\
\cellcolor{gray!10}FL:4.0~Hz  & \cellcolor{gray!10}$-0.238$ & \cellcolor{gray!10}0.095 & \cellcolor{gray!10}\textbf{0.012} & \cellcolor{gray!10}LU:trunk\_Pitch\_Z & \cellcolor{gray!10}$-0.229$ & \cellcolor{gray!10}0.057 & \cellcolor{gray!10}$\mathbf{<0.001}$ \\
FL:4.4~Hz  & $-0.175$ & 0.095 & 0.065 & \cellcolor{gray!10}LU:trunk\_Roll & \cellcolor{gray!10}$-0.257$ & \cellcolor{gray!10}0.067 & \cellcolor{gray!10}$\mathbf{<0.001}$ \\
FL:5.6~Hz  & $-0.074$ & 0.095 & 0.435 & \cellcolor{gray!10}LU:trunk\_X & \cellcolor{gray!10}$-0.676$ & \cellcolor{gray!10}0.049 & \cellcolor{gray!10}$\mathbf{<0.001}$ \\
\cellcolor{gray!10}FL:6.8~Hz  & \cellcolor{gray!10}$-0.209$ & \cellcolor{gray!10}0.095 & \cellcolor{gray!10}\textbf{0.027} & \cellcolor{gray!10}LU:trunk\_Y & \cellcolor{gray!10}$-0.382$ & \cellcolor{gray!10}0.056 & \cellcolor{gray!10}$\mathbf{<0.001}$ \\
\cellcolor{gray!10}FL:7.2~Hz  & \cellcolor{gray!10}$-0.244$ & \cellcolor{gray!10}0.095 & \cellcolor{gray!10}\textbf{0.010} & \cellcolor{gray!10}LU:trunk\_Yaw & \cellcolor{gray!10}$-0.541$ &\cellcolor{gray!10}0.070 & \cellcolor{gray!10}$\mathbf{<0.001}$ \\
\cellcolor{gray!10}FL:7.6~Hz  & \cellcolor{gray!10}$-0.271$ & \cellcolor{gray!10}0.094 & \cellcolor{gray!10}\textbf{0.004} & \cellcolor{gray!10}LU:trunk\_Z & \cellcolor{gray!10}$-0.603$ & \cellcolor{gray!10}0.050 & \cellcolor{gray!10}$\mathbf{<0.001}$ \\
\cellcolor{gray!10}FL:8.0~Hz  & \cellcolor{gray!10}$-0.314$ & \cellcolor{gray!10}0.095 & \cellcolor{gray!10}\textbf{0.001} & \cellcolor{gray!10}NT:head\_Pitch\_Z &  \cellcolor{gray!10}0.162   & \cellcolor{gray!10}0.054 & \cellcolor{gray!10}\textbf{0.003} \\
\cellcolor{gray!10}FL:8.4~Hz  & \cellcolor{gray!10}$-0.335$ & \cellcolor{gray!10}0.095 & \cellcolor{gray!10}$\mathbf{<0.001}$ & \cellcolor{gray!10}NT:head\_Roll & \cellcolor{gray!10}0.120  & \cellcolor{gray!10}0.051 & \cellcolor{gray!10}\textbf{0.017} \\
\cline{5-8}
\cellcolor{gray!10}FL:8.8~Hz  & \cellcolor{gray!10}$-0.357$ & \cellcolor{gray!10}0.095 & \cellcolor{gray!10}$\mathbf{<0.001}$  & \cellcolor{gray!10}NT:head\_X &   \cellcolor{gray!10}0.133   & \cellcolor{gray!10}0.052 &\cellcolor{gray!10}\textbf{0.010} \\
\cellcolor{gray!10}FL:9.2~Hz  & \cellcolor{gray!10}$-0.339$ & \cellcolor{gray!10}0.095 & \cellcolor{gray!10}$\mathbf{<0.001}$ & NT:head\_Y & $-0.045$ & 0.057 & 0.428 \\
\cellcolor{gray!10}FL:9.6~Hz  & \cellcolor{gray!10}$-0.331$ & \cellcolor{gray!10}0.096 &\cellcolor{gray!10}\textbf{0.001} & NT:head\_Yaw & $-0.018$ & 0.054 & 0.747 \\
\cellcolor{gray!10}FL:10.0~Hz &\cellcolor{gray!10}$-0.304$ &\cellcolor{gray!10}0.097 &\cellcolor{gray!10}\textbf{0.002} & \cellcolor{gray!10}NT:head\_Z &   \cellcolor{gray!10}0.252   & \cellcolor{gray!10}0.052 & \cellcolor{gray!10}$\mathbf{<0.001}$ \\
\cellcolor{gray!10}FL:10.4~Hz &\cellcolor{gray!10}$-0.275$ &\cellcolor{gray!10}0.097 &\cellcolor{gray!10}\textbf{0.005} & \cellcolor{gray!10}NT:pelvis\_Pitch\_X & \cellcolor{gray!10}0.149  & \cellcolor{gray!10}0.072 & \cellcolor{gray!10}\textbf{0.040} \\
\cellcolor{gray!10}FL:10.8~Hz &\cellcolor{gray!10}$-0.242$ &\cellcolor{gray!10}0.096 & \cellcolor{gray!10}\textbf{0.012} & NT:pelvis\_Pitch\_Z &   0.067   & 0.067 & 0.320 \\
                              &                             &                         &                                  & NT:pelvis\_Roll &   0.079   & 0.051 & 0.123 \\
                              &                             &                         &                                  & NT:pelvis\_Yaw & $-0.024$ & 0.055 & 0.663 \\
                              &                             &                         &                                  & NT:trunk\_Pitch\_X &   0.059   & 0.060 & 0.323 \\
                              &                             &                         &                                  & \cellcolor{gray!10}NT:trunk\_Pitch\_Z & \cellcolor{gray!10}$-0.139$ & \cellcolor{gray!10}0.060 & \cellcolor{gray!10}\textbf{0.021} \\
                              &                             &                         &                                  & NT:trunk\_Roll &   0.078   & 0.071 & 0.272 \\
                              &                             &                         &                                  & NT:trunk\_X &   0.046   & 0.051 & 0.368 \\
                              &                             &                         &                                  & NT:trunk\_Y &   0.065   & 0.057 & 0.252 \\
                              &                             &                         &                                  & \cellcolor{gray!10}NT:trunk\_Yaw & \cellcolor{gray!10}$-0.472$ &\cellcolor{gray!10}0.071 & \cellcolor{gray!10}$\mathbf{<0.001}$ \\
                              &                             &                         &                                  & NT:trunk\_Z &   0.082   & 0.052 & 0.113 \\
\bottomrule
\end{tabular}
\end{small}
\end{table*}

\subsection{Effect sizes}

Cohen's $f^2$ effect sizes for the fixed-effect blocks of the statistical models are reported in Table~\ref{tab:f2}. 
For RQ1, the \textit{Experiment} main effect and its interactions with \textit{Response} and \textit{Frequency} all showed large effects. 
For RQ2, all \textit{Condition}-related blocks showed negligible $f^2$, indicating that posture explains a small proportion of total variance relative to the dominant contribution of \textit{Response} -- consistent with the \textit{Condition} coefficients reflecting real but modest shifts in FRF magnitude.

\begin{table}[h]
\centering
\caption{Cohen's $f^2$ effect sizes for fixed-effect blocks in the 
final interaction models. Response ($\mathrm{Body}_i$) is omitted 
as its $f^2$ reflects unit differences across responses 
rather than a substantive effect size (see 
Section~\ref{sec:Statistical analysis}).}
\label{tab:f2}
\begin{tabular}{llrr}
\toprule
RQ & Block & $f^2$ & Size \\
\midrule
RQ1 & Experiment                  & 4.94  & Large \\
RQ1 & Response$\times$Experiment  & 0.38  & Large \\
RQ1 & Frequency$\times$Experiment & 3.09  & Large \\
RQ1 & LogInputPSD                 & 0.002 & Negligible \\
\midrule
RQ2 & Condition                   & $\approx$0 & Negligible \\
RQ2 & Response$\times$Condition   & 0.003      & Negligible \\
RQ2 & Frequency$\times$Condition  & $\approx$0 & Negligible \\
RQ2 & LogInputPSD                 & 0.003      & Negligible \\
\bottomrule
\end{tabular}
\end{table}

%% file: 04_Discussion.tex
\section{Discussion} \label{sec:Discussion}

\subsection{Effect of the excitation signal}

RQ1 examined whether the spectrum of the excitation signal itself affects the estimated frequency response function.
The excitation signal had a significant effect on the estimated frequency response function, and this effect grew with frequency: the linear \textit{Frequency}$\times$\textit{Experiment} interaction was significant while the quadratic term was not.
Notably, peak frequencies were broadly similar between the two experiments under the matched posture. Head pitch peaked around 3.6--3.8~Hz in both, and trunk pitch around 4.2--4.4~Hz, suggesting the excitation signal spectrum primarily affects the amplitude of frequency response functions rather than the location of resonance frequencies. 
This is consistent with \cite{hinz2010seat}, who found that excitation alters transmitted amplitude alongside resonance frequency, and with nonlinear soft tissue behaviour reported by \citet{matsumoto2002non} and  \citet{mansfield2000nonlinear}.
A notable exception was head for-aft, where the peak frequency differed between experiments (1.5~Hz in Experiment 1 versus 3.2~Hz in Experiment 2), suggesting the excitation spectrum can also shift resonance location in specific responses.
The sensitivity analysis further showed that the absolute magnitude of the experiment effect was smaller when coherence was used as an observation weight ($\beta=-0.253$; see supplementary material) than as a fixed-effect covariate ($\beta=-0.419$; see supplementary material), underscoring that comparisons across studies with differing excitation spectra are sensitive not only to genuine transmission differences but also to differences in estimate reliability. 
To our knowledge coherence has not previously been incorporated as an observation weight in statistical models of seat-to-body frequency response functions. 
It is more commonly reported descriptively as a quality indicator or used to apply a binary exclusion threshold.
The present approach allows unreliable estimates to contribute proportionally less to the model rather than being excluded entirely, which may be preferable when coherence varies systematically with the excitation spectrum.

The question of which excitation spectrum is most appropriate for seat-to-body frequency response function measurement remains open. 
Studies in the literature have used a variety of approaches: flat Gaussian random vibration \citep{paddan1988transmission}, random vibration across a broad frequency range with varying magnitude \citep{hinz2010seat, matsumoto2002non}, sinusoidal excitation at discrete frequencies \citep{nawayseh2020tri, zimmermann1997effects}, and multi-axis random excitation at several amplitude levels \citep{zheng2019fore}. 
The present results suggest that differences in spectrum shape produce systematic differences in estimated frequency response function magnitude, particularly at higher frequencies where coherence is lower. 
Neither a steep declining-ramp spectrum nor a near-constant spectrum may be optimal: the former provides insufficient excitation energy at higher frequencies, reducing coherence there, while the latter may underweight 
the lower frequency range where whole-body vibration energy is typically concentrated in real vehicle environments. 
An intermediate approach, with relatively higher amplitude at lower frequencies to ensure adequate coherence there, while maintaining sufficient energy across the full analysis range, may provide more reliable estimates across the full frequency range of interest. 
Establishing a consensus excitation protocol would improve the comparability of seat-to-body frequency response functions across studies.

\subsection{Effect of body segment}

The trunk segment showed the broadest and largest sensitivity to both excitation signal spectrum and posture.
For the excitation signal comparison, trunk interactions ranged from $\beta=-1.057$ for trunk fore-aft to $\beta=0.903$ for trunk vertical, substantially larger in absolute magnitude than the corresponding pelvis interactions (ranging from $\beta=0.250$ to $\beta=0.298$). 
Head responses showed a more selective pattern: rotational responses (head roll $\beta=-0.599$, head yaw $\beta=-0.613$) were consistently affected, while translational responses did not reach significance.
This is broadly consistent with \citet{nawayseh2020tri}, who reported a whole-body resonance peak around 2-2.4~Hz across all body segments under fore-aft excitation. 
While \citet{nawayseh2020tri} found head transmissibility to be highest in absolute magnitude, the present results suggest trunk responses are most sensitive to changes in excitation signal spectrum and posture (a distinction between absolute transmission level and sensitivity to experimental factors). 
Pelvis responses were generally the least affected, although not uniformly so. 
Under the leg-up posture, pelvis roll showed an interaction ($\beta=-0.506$) of comparable magnitude to several trunk responses.
\citet{matsumoto2002non} reported resonance frequencies in the pelvis and lumbar spine around 5~Hz and 8--12~Hz, attributed to the interaction of the seat with soft tissues and body geometry \citep{mansfield2000nonlinear}. 
The present data show pelvis pitch peaking between 4.0~Hz and 9.6~Hz under vertical excitation depending on posture, suggesting that posture is one factor modulating where within this frequency range the pelvis resonance occurs. 
This segment-dependent sensitivity is consistent with \citet{mirakhorlo2022effects}, in which postural and input-related changes are mediated primarily through active trunk and head control rather than being distributed uniformly across body segments.

\subsection{Effect of response direction}

Within each body segment, direction of response was a significant source of variation. 
Rotational and translational FRFs did not divide clearly into more or less sensitive groups.
They both showed significant effects depending on the specific direction 
and excitation axis.

Pitch responses showed a clear asymmetry by excitation axis: trunk pitch was more sensitive under fore-aft excitation, while head and pelvis pitch were more sensitive under vertical excitation. 
\citet{zheng2019fore} reported that the primary resonance mode under fore-aft excitation involves bending of the lumbar and lower thoracic spine alongside shear deformation at the ischial tuberosities, which is consistent with trunk pitch being particularly responsive to fore-aft input.
These direction-specific patterns have a practical implication.
\citet{m2010influence} similarly reported direction-dependent effects of postural support: back support attenuated vertical vibration at all body locations while simultaneously increasing fore-aft transmissibility at the upper thoracic spine, showing that the same postural change produces opposing effects depending on response direction.
Together, these findings illustrate that the choice of response direction materially affects what effect of excitation spectrum or posture is estimated.
Studies reporting only a subset of response directions may therefore miss effects that are direction-specific, or overestimate the generalisability of their findings.

\subsection{Effect of posture}

Posture reshaped the frequency response function rather than uniformly scaling it, with effects that varied by both response direction and frequency.

The leg-up posture is particularly notable as a largely unstudied configuration in whole-body vibration research, such posture can be adopted in different transport modes. 
It produced the most pervasive reduction in frequency response function magnitude across body segments, with the largest effect in trunk fore-aft 
($\beta=-0.676$, $p<0.001$). 
This suggests that lower limb position can substantially alter the dynamic response of the seated body, with implications for vibration assessments in vehicles where occupants may adopt varied leg positions. 
However, unpleasant feelings might occur with numbing of the lower limb or discomfort in lower back. 

The forward-lean posture produced a more frequency-concentrated reduction, becoming significant from 2.4~Hz and reaching its largest value around 8--9~Hz ($\beta=-0.357$ at 8.8~Hz).

Trunk yaw responses showed significant reductions across all three non-neutral postures, including leg-up where no tablet was held ($\beta=-0.541$), forward lean ($\beta=-0.481$), and erect with tablet ($\beta=-0.472$). 
This suggests trunk yaw reduction reflects a general effect of deviating from the neutral erect posture rather than being specific to arm engagement. 
The forward-lean posture additionally showed significant reductions in head yaw ($\beta=-0.490$, $p<0.001$) and pelvis yaw ($\beta=-0.344$, $p<0.001$), beyond the trunk yaw reduction common to all non-neutral postures. 
A possible explanation is that in the forward-lean condition, 
participants rested their elbows on their thighs while holding the tablet, creating a closed kinematic chain between the arms, thighs, and trunk. 
This configuration may have constrained lateral rotational movement at both the pelvis and head, reducing yaw responses relative to the normal erect posture.

Beyond yaw, the two tablet postures differed in their additional effects.
The erect tablet posture showed increases in pitch and vertical head responses (head vertical $\beta=0.252$, $p<0.001$; head pitch under vertical excitation $\beta=0.162$, $p=0.003$). 
This may reflect the postural constraint of holding a tablet with elbows at $90^\circ$, which introduces an additional dynamic load on the upper body. 
\citet{mansfield2005effect} suggested that arm engagement can act as an additional vibration input to the seated body, consistent with the observed increases in pitch and vertical head responses.
The forward-lean tablet posture produced a broader frequency-concentrated reduction than the erect tablet posture, extending across the upper frequency range as described above. 


These differences between postures extended to resonance frequency locations, not just magnitudes.
Trunk pitch under fore-aft excitation peaked at 4.4~Hz in the normal erect posture. 
It shifted to 6.0~Hz in leg-up and 6.8~Hz in erect with tablet, and dropped to 1.6~Hz in the forward-lean posture. 
One possible explanation for the higher trunk pitch frequency in the erect tablet posture is that holding the tablet with elbows at $90^\circ$ introduced additional stiffness to the trunk-arm system, shifting the resonance upward.
Pelvis pitch under vertical excitation showed similarly large shifts, from 8.0~Hz in the normal errect posture to 4.4~Hz in leg-up and 9.6~Hz in forward lean. 
\citet{bhiwapurkar2016effects} reported a lateral peak at 2~Hz in both postures tested (upright with backrest and hands on lap, and forward lean with hands on table), with an additional peak around 6~Hz 
in the forward-lean condition only. 
The present data show a comparable lateral resonance around 2.0--2.8~Hz depending on posture, though no additional peak was identified.

These findings add to prior reports of posture-related resonance shifts, though the direction and magnitude vary across studies. 
\citet{paddan1988transmission} reported peaks shifting to higher frequencies (8--15~Hz) with an erect but unsupported back posture. 
This contrasts with the present forward-lean data, where trunk pitch 
dropped to 1.6~Hz, suggesting that the direction of resonance shift depends on which aspect of posture changes and which response direction is measured. 
\citet{mandapuram2011analyses} reported that backrest contact shifts peak transmissibility to lower frequencies (from 2--3~Hz to 1--2~Hz), implying that loss of backrest contact should increase peak frequency. 
The present forward-lean data show the opposite pattern: trunk pitch dropped to 1.6~Hz despite loss of backrest contact, suggesting that the forward lean itself or the placement of elbows on the thighs, rather than backrest contact alone, is the dominant factor shifting the resonance in this case.

Although the posture effects were statistically significant, effect size analysis indicated that posture accounts for a small proportion of total variance relative to the dominant contribution of response direction ($f^2\approx0$ for all Condition blocks; Table~\ref{tab:f2}). 
The posture effects therefore reflect real but modest shifts in frequency response function magnitude and shape. 
These modest shifts nonetheless have practical relevance, as posture \citep{papaioannou2021assessment} or varying fidelity in STHT \cite{papaioannou2023impact} has been shown to substantially affect the assessment of comfort, suggesting that even small changes in transmission characteristics may contribute meaningfully to occupant discomfort or its assessment accuracy.

\subsection{Limitations}

Several limitations should be considered when interpreting these results.
First, the two experiments were sampled on disjoint frequency grids, requiring a continuous quadratic frequency term for the excitation comparison; any finer-grained frequency structure in the experiment effect could not be resolved on this basis.
Second, the excitation comparison was between-subjects, so individual differences in body composition or vibration sensitivity cannot be fully separated from the excitation effect.
Third, the magnitude of the experiment and posture effects depends on how coherence is handled in the model; while the direction and pattern of effects were consistent across specifications, the absolute magnitudes should be interpreted with this in mind.
Fourth, pelvis translational responses were excluded due to data quality concerns, so the pelvis findings are limited to rotational responses and cannot be directly compared to studies reporting full six-degree-of-freedom pelvis transmissibility.
Fifth, the excitation comparison was restricted to a single posture and the posture comparison to a single excitation spectrum; it therefore remains untested whether the effects generalise across the other factor.

%% file: 05_Conclusion.tex
\section{Conclusion} \label{sec:Conclusion}

This paper presents a within-subject experiment recording seat-to-head, seat-to-trunk, and seat-to-pelvis frequency response functions across four seated postures, and uses these data together with a previously collected dataset to 
examine how the input excitation signal and sitting posture affect vibration transmission to the body. 
Linear mixed-effects modeling with coherence-based observation 
weighting was used throughout.

The shape of the excitation signal affected vibration transmission estimates, with differences growing with frequency and concentrated in trunk responses. This means that vibration measurements from studies using different excitation signals cannot be compared directly. 
Accounting for measurement coherence is important in this comparison, as estimate reliability varies systematically with the excitation spectrum.

Sitting posture changed the pattern of vibration transmission rather than simply scaling it up or down. 
Crossing one leg over the other reduced vibration transmission across most body directions and segments. 
Leaning forward reduced transmission at frequencies above 2.4~Hz. 
Holding a tablet upright increased head nodding and vertical head motion, while reducing trunk rotation. 
Although these posture effects were statistically robust, they account for a small proportion of total variance relative to the dominant influence of response direction, suggesting modest practical magnitude.

Together, these findings have two practical implications. 
First, vibration measurements from studies using different excitation signals should not be compared directly without accounting for coherence, as estimate reliability varies systematically with the excitation spectrum. 
Second, vibration assessments should explicitly account for posture rather than assume a single reference posture is representative, particularly as vehicle interiors increasingly accommodate more varied seated positions.

%% file: 06_Appendix.tex
\section{Model selection} \label{sec:appendix_model_selection}

For each RQ, a sequence of progressively more complex models was fitted to justify each modeling decision before arriving at the final model (Eq.~\ref{eq:rq1_final} and \ref{eq:rq2_final} -- Section \ref{sec:Statistical analysis}). 
Models were fit by maximum likelihood (ML) to allow formal comparison via likelihood-ratio tests (LRT). 
The baseline model included Response, Experiment (RQ1) or Condition (RQ2), and Frequency as fixed effects, with no input PSD covariate or coherence weighting:

\begin{equation}
\begin{split}
H_{\log} \sim \mathrm{Response} + \mathrm{Experiment} + \mathrm{Frequency} + \\ \mathrm{Frequency}^2 + (1 + \mathrm{Body} + \mathrm{Frequency} \mid \mathrm{Subject})
\label{eq:rq1_baseline}
\end{split}
\end{equation}

\begin{equation}
\begin{split}
H_{\log} \sim \mathrm{Condition} + \mathrm{Response} + \mathrm{Frequency_{cat}} +\\ (1 + \mathrm{Body} + \mathrm{Frequency} \mid \mathrm{Subject})
\label{eq:rq2_baseline}
\end{split}
\end{equation}

\begin{table}[H]
\centering
\footnotesize
\caption{Model comparison statistics for RQ1 and RQ2. $^\dagger$Coherence-weighted refit: AIC reported descriptively only; not compared via likelihood-ratio test since weighting changes the likelihood being optimized.}
\label{tab:lrt_combined}
\begin{tabular}{lrrrr}
\toprule
 & Baseline & + PSD & Coherence $^\dagger$ & Interaction \\
\midrule
\multicolumn{5}{l}{\textbf{RQ1}} \\
\midrule
DF        & 32        & 33        & 33        & 52 \\
AIC       & 49,75     & 49,67     & 42,71     & 41,15 \\
LogLik    & $-24,84$ & $-24,80$ & $-21,32$ & $-20,52$ \\
$\chi^2$  & --        & 82.56     & --        & 1602.8 \\
$\Delta$DF& --        & 1         & --        & 19 \\
$p$       & --        & $<0.001$  & --        & $<0.001$ \\
\midrule
\multicolumn{5}{l}{\textbf{RQ2}} \\
\midrule
DF        & 58        & 59        & 59        & 188 \\
AIC       & 179,26    & 179,08    & 144,38    & 142,91 \\
LogLik    & $-89,57$  & $-89,48$  & $-72,13$  & $-71,27$ \\
$\chi^2$  & --        & 185.04    & --        & 1729.2 \\
$\Delta$DF& --        & 1         & --        & 129 \\
$p$       & --        & $<0.001$  & --        & $<0.001$ \\
\bottomrule
\end{tabular}
\end{table}

\noindent Log-transformed input PSD ($PSD_{\log}$) was then added to test whether bin-to-bin variation in excitation energy accounted for any part of the Experiment or Condition effect:

\begin{equation}
\begin{split}
H_{\log} \sim \mathrm{Response} + \mathrm{Experiment} + \mathrm{Frequency} + \\ \mathrm{Frequency}^2 + PSD_{\log} + (1 + \mathrm{Body} + \mathrm{Frequency} \mid \mathrm{Subject})
\label{eq:rq1_psd}
\end{split}
\end{equation}

\begin{equation}
\begin{split}
H_{\log} \sim \mathrm{Condition} + \mathrm{Response} + \mathrm{Frequency_{cat}} +\\ PSD_{\log} + (1 + \mathrm{Body} + \mathrm{Frequency} \mid \mathrm{Subject})
\label{eq:rq2_psd}
\end{split}
\end{equation}

\noindent Coherence-based observation weighting was then introduced, as described in Section \ref{sec:Statistical analysis}.
Because weighting changes the likelihood being optimized, this step is not amenable to a formal LRT and was instead assessed descriptively via AIC:

\begin{equation}
\begin{split}
H_{\log} \sim \mathrm{Response} + \mathrm{Experiment} + \mathrm{Frequency} + \\ \mathrm{Frequency}^2 + PSD_{\log} + (1 + \mathrm{Body} + \mathrm{Frequency} \mid \\ \mathrm{Subject}),  \mathrm{weights} = \mathrm{Coherence}
\label{eq:rq1_weighted}
\end{split}
\end{equation}

\begin{equation}
\begin{split}
H_{\log} \sim \mathrm{Condition} + \mathrm{Response} + \mathrm{Frequency_{cat}} +\\ PSD_{\log} + (1 + \mathrm{Body} + \mathrm{Frequency} \mid \\ \mathrm{Subject}), \mathrm{weights} = \mathrm{Coherence}
\label{eq:rq2_weighted}
\end{split}
\end{equation}

Full interaction terms were then added to test whether the effects of Experiment or Condition varied across response directions and frequency. 
This is the final model reported in the main text (Eq.~\ref{eq:rq1_final} and \ref{eq:rq2_final}). 
Model comparison statistics for each step are reported in Table~\ref{tab:lrt_combined}. At each LRT-testable step, inclusion of the additional terms significantly improved model fit ($p<0.001$). 
The large AIC reduction associated with coherence weighting ($\Delta\mathrm{AIC}=-6{,}956$ for RQ1; $\Delta\mathrm{AIC}=-34{,}702$ for RQ2) further confirms that downweighting unreliable observations substantially improves the model's description of the data.

\section{Peak frequency and magnitude} \label{sec: appendix Peak frequency and magnitude}

Tables~\ref{tab:peaks_X}, \ref{tab:peaks_Y}, and \ref{tab:peaks_Z} report the dominant peak frequency and magnitude per posture and response direction.

\begin{table}[!b]
\centering
\footnotesize
\caption{Peak frequency and magnitude (including mean -- M and standard deviation -- SD), for $X$ perturbation (Pert.), per posture (Pos.).}
\label{tab:peaks_X}
\begin{tabular}{lllrrrr}
\toprule
Pos. & Pert. & Response & \multicolumn{2}{c}{\shortstack{Peak Freq.\\ (Hz)}} & \multicolumn{2}{c}{Peak Mag.} \\
&  & & M & SD & M & SD \\
\midrule
NO & X & Head X & 3.20 & 2.59 & 1.36 & 6560.30 \\
NO & X & Head Pitch & 3.60 & 1.98 & 933.18 & 290.82 \\
NO & X & Trunk X & 8.40 & 2.03 & 1.23 & 251.93\\
NO & X & Trunk Pitch & 4.40 & 1.86 & 140.73 & 2525.50 \\
NO & X & Pelvis Pitch & 4.00 & 2.86 & 98.04 & 6962.1 \\
LU & X & Head X & 2.40 & 2.70 & 1.27 & 4377.7 \\
LU & X & Head Pitch & 3.6 & 2.59 & 860.02 & 1604.90 \\
LU & X & Trunk X & 8.40 & 1.77 & 1.25 & 319.07 \\
LU & X & Trunk Pitch & 6.00 & 2.09 & 124.04 & 293.15 \\
LU & X & Pelvis Pitch & 4.40 & 2.71 & 49.15 & 4467.1 \\
FL & X & Head X & 1.60 & 2.07 & 1.82 & 5885.40 \\
FL & X & Head Pitch & 3.20 & 2.43 & 343.16 & 17623.00\\
FL & X & Trunk X & 4.00 & 2.07 & 0.91 & 6591\\
FL & X & Trunk Pitch & 1.60 & 1.88 & 185.69 & 6763.70\\
FL & X & Pelvis Pitch & 1.60 & 2.68 & 66.87 & 10510.00 \\
NT & X & Head X & 3.20 &  1.96 & 1.35 & 3915.30\\
NT & X & Head Pitch & 4.80 & 1.83 & 800.23 & 402.84\\
NT & X & Trunk X & 8.80 & 1.82 & 0.80 & 182.28\\
NT & X & Trunk Pitch & 6.80 & 2.06 & 89.39 & 350.71\\
NT & X & Pelvis Pitch & 4.40 & 2.46 & 93.75 & 258.98\\
\bottomrule
\end{tabular}
\end{table}

\begin{table}[!h]
\centering
\footnotesize
\caption{Peak frequency and magnitude (including mean -- M and standard deviation -- SD), $Z$ perturbation (Pert.), per posture (Pos.).}
\label{tab:peaks_Z}
\begin{tabular}{lllrrrr}
\toprule
Pos. & Pert. & Response & \multicolumn{2}{c}{\shortstack{Peak Freq.\\ (Hz)}} & \multicolumn{2}{c}{Peak Mag.} \\
&  & & M & SD & M & SD \\
\midrule
NO & Z & Head Z & 4.4 & 2.39 & 1.15 & 236.63 \\
NO & Z & Head Pitch & 4.0 & 3.16 & 427.44 & 214.59\\
NO & Z & Trunk Z & 5.6 & 2.54 & 1.68 &  11920\\
NO & Z & Trunk Pitch & 5.2 & 2.77 & 235.79 & 9210.5 \\
NO & Z & Pelvis Pitch & 8.0 & 2.41 & 75.97 & 127.71\\
LU & Z & Head Z & 5.2 & 1.75 & 0.86 & 5232.9 \\
LU & Z & Head Pitch & 4.4 & 2.65 & 513.54 & 35851 \\
LU & Z & Trunk Z & 5.6 & 2.14 & 1.71 & 198.26 \\
LU & Z & Trunk Pitch & 4.8 & 2.22 & 299.49 & 182.08\\
LU & Z & Pelvis Pitch & 4.4 & 2.53 & 57.64 & 121.88\\
FL & Z & Head Z & 10.8 & 2.34 & 0.52 & 138.12\\
FL & Z & Head Pitch & 4.4 & 2.47 & 321.47 & 144.58\\
FL & Z & Trunk Z & 10.8 & 2.64 & 0.68 & 4602\\
FL & Z & Trunk Pitch & 6.0 & 2.42 & 82.26 & 14158\\
FL & Z & Pelvis Pitch & 9.6 & 2.53 & 30.14 & 253.12 \\
NT & Z & Head Z & 4.8 & 2.53 & 1.40 & 265.57\\
NT & Z & Head Pitch & 6.0 & 2.68 & 231.22 & 227.27\\
NT & Z & Trunk Z & 4.8 & 2.20 & 1.77 & 170.31\\
NT & Z & Trunk Pitch & 5.6 & 2.64 & 134.66 &  1204.7\\
NT & Z & Pelvis Pitch & 5.2 & 2.34 & 102.25 &  1603.5\\
\bottomrule
\end{tabular}
\end{table}

\begin{table}[!t]
\centering
\footnotesize
\caption{Peak frequency and magnitude (including mean -- M and standard deviation -- SD), $Y$ perturbation (Pert.), per posture (Pos.).}
\label{tab:peaks_Y}
\begin{tabular}{lllrrrr}
\toprule
Pos. & Pert. & Response & \multicolumn{2}{c}{\shortstack{Peak Freq.\\ (Hz)}} & \multicolumn{2}{c}{Peak Mag.} \\
&  & & M & SD & M & SD \\
\midrule
NO & Y & Head Y & 1.6 & 2.48 & 1.88 & 22643\\
NO & Y & Head Roll & 1.6 & 2.48 & 458.23 & 4925.9 \\
NO & Y & Head Yaw & 5.2 & 2.60 & 216.28 & 24906\\
NO & Y & Trunk Y & 10.8 & 3.31 & 1.87 & 10007\\
NO & Y & Trunk Roll & 2.4 & 2.90 & 285.22 & 160.77 \\
NO & Y & Trunk Yaw & 2.8 & 2.62& 221.09 & 5672.8\\
NO & Y & Pelvis Roll & 2.4 & 1.83 & 389.54 & 267.79 \\
NO & Y & Pelvis Yaw & 2.4 & 2.69 & 427.13 & 5449.6\\
LU & Y & Head Y & 1.6 & 2.55& 1.86 & 10876 \\
LU & Y & Head Roll & 2.8 &  2.81 & 438.62 & 23987 \\
LU & Y & Head Yaw & 4.8 & 3.52 & 251.53 & 6763.9\\
LU & Y & Trunk Y & 3.6 & 2.59 & 1.73 & 10145\\
LU & Y & Trunk Roll & 2.8 & 1.79 & 302.28 & 2986.5\\
LU & Y & Trunk Yaw & 5.2 & 2.80 & 221.58 & 5971.2 \\
LU & Y & Pelvis Roll & 2.8 & 1.84 & 283.63 & 3255.7 \\
LU & Y & Pelvis Yaw & 2.4 & 2.24 & 340.15 & 255.83\\
FL & Y & Head Y & 1.2 & 2.71 & 2.18 & 4075.7 \\
FL & Y & Head Roll & 1.2 & 2.14 & 314.86 & 249.23 \\
FL & Y & Head Yaw & 2.4 & 2.35& 216.60 &20917 \\
FL & Y & Trunk Y & 3.6 & 2.19 & 0.86 & 12377\\
FL & Y & Trunk Roll & 1.2 & 2.34 & 218.52 & 150.29\\
FL & Y & Trunk Yaw & 2.0 & 2.48 & 94.80 & 117.94\\
FL & Y & Pelvis Roll & 2.8 & 1.57 & 141.24&  202.7 \\
FL & Y & Pelvis Yaw & 2.8 & 2.45 & 133.41 & 241.13\\
NT & Y & Head Y & 1.2 & 2.73 & 1.92 & 8011.5\\
NT & Y & Head Roll & 1.2 & 1.88 & 361.55 & 148.64\\
NT & Y & Head Yaw & 3.2 & 2.09 & 216.00 & 10709\\
NT & Y & Trunk Y & 10.8 &  2.09 & 1.71 & 10709\\
NT & Y & Trunk Roll & 2.0 & 2.32 & 210.09 & 5603.2\\
NT & Y & Trunk Yaw & 2.8 & 2.00 & 204.58 & 36520\\
NT & Y & Pelvis Roll & 6.0 & 2.37 & 282.48 & 193.58\\
NT & Y & Pelvis Yaw & 2.8 & 2.99 & 314.40 & 11921\\
\bottomrule
\end{tabular}
\end{table}